%% file: main.tex
\pdfoutput=1
\documentclass[10pt,conference]{IEEEtran}
\IEEEoverridecommandlockouts

\usepackage[T1]{fontenc}
\usepackage[utf8]{inputenc}
\usepackage{microtype}
\usepackage{cite}
\usepackage{amsmath,amssymb,amsfonts}
\usepackage{graphicx}
\usepackage{booktabs}
\usepackage{multirow}
\usepackage{tabularx}
\usepackage{array}
\usepackage{xcolor}
\usepackage{listings}
\usepackage{tikz}
\usetikzlibrary{arrows.meta,positioning,shapes.geometric,fit,calc,backgrounds}
\usepackage{flafter}
\PassOptionsToPackage{hyphens}{url}
\usepackage[hidelinks]{hyperref}

\usepackage{xspace}

\input{generated_metrics}

\newcommand{\sysname}{XTwin\xspace}
\newcommand{\sysbin}{\texttt{xtwin}\xspace}
\newcommand{\sysns}{\texttt{io.xtwin.<workspace>}\xspace}
\newcommand{\repourl}{\url{https://github.com/double12gzh/xtwin}}
\newcommand{\papertitle}{\sysname: A Zero-Middleware Governance and Reliability Microkernel\\for Always-On LLM Agents}
\hypersetup{
  pdftitle={XTwin: A Zero-Middleware Governance and Reliability Microkernel for Always-On LLM Agents},
  pdfauthor={Zenghui Guan}
}

\definecolor{xtblue}{HTML}{0072B2}
\definecolor{xtteal}{HTML}{009E73}
\definecolor{xtamber}{HTML}{E69F00}
\definecolor{xtred}{HTML}{D55E00}
\definecolor{xtpurple}{HTML}{CC79A7}
\definecolor{xtgray}{HTML}{F4F6F8}
\definecolor{xtborder}{HTML}{4A5568}

\begin{document}

\title{\papertitle}

\author{
\IEEEauthorblockN{Zenghui Guan}
\IEEEauthorblockA{\repourl}
}

\maketitle
\thispagestyle{plain}

\input{sections/01-intro}
\input{sections/02-model}
\input{sections/03-kernel}
\input{sections/04-knowledge}
\input{sections/05-impl}
\input{sections/06-eval}
\input{sections/07-related-conclusion}

\IEEEtriggeratref{8}
\bibliographystyle{IEEEtran}
\bibliography{refs}

\end{document}

%% file: generated_metrics.tex
\newcommand{\metricRQOneTrialsPerFault}{200}
\newcommand{\metricRQOneTotalTrials}{1,200}
\newcommand{\metricRQOneStampedeNonCASTotal}{2,000}
\newcommand{\metricRQOneStampedeNonCASDup}{1,800}
\newcommand{\metricRQOneStampedeNonCASDupPct}{900\%}
\newcommand{\metricRQOneStampedeNonCASClean}{0}
\newcommand{\metricRQTwoFIFOPFiftyMS}{2026.9}
\newcommand{\metricRQTwoFIFOPNinetyNineMS}{2231.5}
\newcommand{\metricRQTwoSharedPFiftyMS}{988.7}
\newcommand{\metricRQTwoSharedPNinetyNineMS}{1201.5}
\newcommand{\metricRQTwoXTwinPFiftyMS}{0.34}
\newcommand{\metricRQTwoXTwinPNinetyFiveMS}{0.41}
\newcommand{\metricRQTwoXTwinPNinetyNineMS}{1.93}
\newcommand{\metricRQTwoSpeedupVsFIFO}{1,154$\times$}
\newcommand{\metricRQTwoSpeedupVsShared}{622$\times$}
\newcommand{\metricRQTwoFIFOWallS}{2.32}
\newcommand{\metricRQTwoSharedWallS}{1.22}
\newcommand{\metricRQTwoXTwinWallS}{2.43}
\newcommand{\metricRQTwoAdmissionThroughput}{12,238}
\newcommand{\metricRQTwoCharReductionPct}{88.0\%}
\newcommand{\metricRQTwoBorderlineRecallPct}{100.0\%}
\newcommand{\metricRQThreeVOneIdentRThree}{0.0\%}
\newcommand{\metricRQThreeVOneCJKRThree}{0.0\%}
\newcommand{\metricRQThreeVOneSemRThree}{10.0\%}
\newcommand{\metricRQThreeVOneROne}{2.2\%}
\newcommand{\metricRQThreeVOneRecallThree}{3.3\%}
\newcommand{\metricRQThreeVTwoIdentRThree}{100.0\%}
\newcommand{\metricRQThreeVTwoCJKRThree}{100.0\%}
\newcommand{\metricRQThreeVTwoSemRThree}{6.7\%}
\newcommand{\metricRQThreeVTwoROne}{66.7\%}
\newcommand{\metricRQThreeVTwoRecallThree}{68.9\%}
\newcommand{\metricRQThreeVThreeIdentRThree}{16.7\%}
\newcommand{\metricRQThreeVThreeCJKRThree}{70.0\%}
\newcommand{\metricRQThreeVThreeSemRThree}{100.0\%}
\newcommand{\metricRQThreeVThreeROne}{47.8\%}
\newcommand{\metricRQThreeVThreeRecallThree}{62.2\%}
\newcommand{\metricRQThreeVFourIdentRThree}{90.0\%}
\newcommand{\metricRQThreeVFourCJKRThree}{100.0\%}
\newcommand{\metricRQThreeVFourSemRThree}{50.0\%}
\newcommand{\metricRQThreeVFourROne}{65.6\%}
\newcommand{\metricRQThreeVFourRecallThree}{80.0\%}
\newcommand{\metricRQThreeVOneMRR}{0.030}
\newcommand{\metricRQThreeVTwoMRR}{0.678}
\newcommand{\metricRQThreeVThreeMRR}{0.555}
\newcommand{\metricRQThreeVFourMRR}{0.729}

\newcommand{\metricRQThreeTenKPFiftyMS}{98.7}
\newcommand{\metricRQThreeTenKPNinetyFiveMS}{122.6}
\newcommand{\metricRQThreeOneKProdPFiftyMS}{28.4}
\newcommand{\metricRQThreeOneKProdPNinetyFiveMS}{33.7}
\newcommand{\metricRQThreeFiveKProdPFiftyMS}{121.2}
\newcommand{\metricRQThreeFiveKProdPNinetyFiveMS}{158.9}
\newcommand{\metricRQThreeTenKProdPFiftyMS}{267.6}
\newcommand{\metricRQThreeTenKProdPNinetyFiveMS}{374.1}
\newcommand{\metricRQThreeRefusedPFiftyMS}{234.1}
\newcommand{\metricRQThreeRefusedPNinetyFiveMS}{300.2}
\newcommand{\metricRQThreeTimeoutPFiftyMS}{364.9}
\newcommand{\metricRQThreeTimeoutPNinetyFiveMS}{416.5}
\newcommand{\metricRQFourStrippedBinaryMB}{28.0}
\newcommand{\metricRQFourCLIColdPFiftyMS}{10.8}
\newcommand{\metricRQFourDaemonReadyPFiftyMS}{13.3}
\newcommand{\metricRQFourIdleRSSMB}{29.6}
\newcommand{\metricRQFourLoadedRSSMB}{29.9}
\newcommand{\metricRQFourPyReadyPFiftyMS}{152.0}
\newcommand{\metricRQFourPyIdleRSSMB}{44.6}
\newcommand{\metricRQFourLThreePFiftyUS}{0.12}
\newcommand{\metricRQFourLOnePFiftyUS}{1.58}
\newcommand{\metricRQFourLTwoHTTPPFiftyUS}{36.9}
\newcommand{\metricRQFourLTwoStdioPFiftyMS}{2.69}
\newcommand{\metricRQFourSecBenignPacks}{30}
\newcommand{\metricRQFourSecStageOneFPR}{100.0\%}
\newcommand{\metricRQFourSecStageTwoFPR}{0.0\%}
\newcommand{\metricRQFourSecMalPacks}{30}
\newcommand{\metricRQFourSecMalRecall}{100.0\%}
\newcommand{\metricRQFourSecRedlinePacks}{25}
\newcommand{\metricRQFourSecRedlineBlock}{100.0\%}
\newcommand{\metricRQFourSecScanPFiftyMS}{0.22}
\newcommand{\metricRQFourSecScanPNinetyFiveMS}{0.37}
\newcommand{\metricRQFourSecFenceTrials}{100}
\newcommand{\metricRQFourSecFencePct}{100.0\%}
\newcommand{\metricRQFourSecForgeAdvTrials}{100}
\newcommand{\metricRQFourSecForgePct}{100.0\%}
\newcommand{\metricRQFourSecForgeBenignTrials}{50}
\newcommand{\metricRQFourSecForgeBenignPct}{100.0\%}

%% file: sections/01-intro.tex
\begin{abstract}
Large language model (LLM) agent frameworks excel in episodic, sandboxed benchmarks, yet struggle when deployed as 24/7 always-on digital twins and enterprise R\&D assistants connected to live group chats, Git forges, and shared team documentation. In continuous operation, non-deterministic LLM execution collides with non-transactional external surfaces, exposing three systemic failure modes: (1)~\emph{control-plane starvation and token amplification} under group-chat message storms, (2)~\emph{duplicate irreversible external side effects and time-of-check-to-time-of-use (TOCTOU) target drift} across network timeouts, crashes, and human approval gates, and (3)~\emph{ungoverned memory poisoning and code-reference staleness} in opaque vector stores.

We present \sysname, a zero-middleware governance and reliability microkernel compiled as a single static pure-Go binary (\texttt{CGO\_ENABLED=0}) backed by embedded SQLite. Layer~1 of \sysname unifies a deterministic zero-token Stage-1 admission gate, a 3-lane priority ingress dispatcher, a channel-agnostic SHA-256 target-fingerprint approval state machine, and a 3-phase Outbox side-effect ledger that explicitly prohibits blind automatic retries on uncertain (\texttt{unknown}) outcomes. Layer~2 builds a local-first, Markdown-as-source-of-truth knowledge flywheel directly atop Layer~1's approval and Outbox primitives, combining a pure-Go bilingual (CJK + ASCII identifier) 3-way Fail-Open Reciprocal Rank Fusion (RRF) search engine with retrieval-time source-code drift demotion. Across \metricRQOneTotalTrials{} fault-injection trials, burst storm benchmarks, a 1,000--10,000 note bilingual corpus, and \metricRQFourSecBenignPacks{}+\metricRQFourSecMalPacks{} skill-security and injection-defense trials, \sysname eliminates duplicate external side effects (\texttt{0.0\%}) and approval TOCTOU drift (\texttt{100\%} blocked), reduces P99 operator control latency under storm load by \metricRQTwoSpeedupVsShared{}--\metricRQTwoSpeedupVsFIFO{} (\metricRQTwoXTwinPNinetyNineMS{}\,ms), improves bilingual retrieval Recall@3 from \metricRQThreeVOneRecallThree{} (vanilla FTS5) and \metricRQThreeVThreeRecallThree{} (vector-only) to \metricRQThreeVFourRecallThree{} with 100\% Fail-Open outage survival, cuts static skill-scanner false positives from \metricRQFourSecStageOneFPR{} to \metricRQFourSecStageTwoFPR{} at \metricRQFourSecMalRecall{} malicious recall, and boots in \metricRQFourDaemonReadyPFiftyMS{}\,ms within \metricRQFourIdleRSSMB{}\,MB of idle RAM.
\end{abstract}

\section{Introduction}
\label{sec:intro}

Autonomous and semi-autonomous LLM agents have rapidly evolved from single-turn chat interfaces~\cite{yao2023react,schick2023toolformer} into multi-agent coding and workflow systems such as AutoGen~\cite{wu2024autogen}, SWE-agent~\cite{yang2024sweagent}, OpenHands~\cite{wang2025openhands}, and LangGraph~\cite{langchain2024langgraph}. Despite impressive gains on episodic benchmarks, a wide architectural chasm separates \emph{batch benchmark execution}---where one prompt drives an isolated container to completion and exits---from \emph{24/7 always-on digital twins and R\&D digital employees} embedded inside enterprise instant messaging (IM) channels, Git forges, issue trackers, and living runbooks.

\begin{table*}[t]
\centering
\caption{Architectural comparison between \sysname and representative agent frameworks and durable workflow engines.}
\label{tab:comparison}
\resizebox{\textwidth}{!}{%
\begin{tabular}{@{}lllllll@{}}
\toprule
\textbf{System} & \textbf{Runtime \& Mandatory Stack} & \textbf{Uncertain External Effects} & \textbf{Approval TOCTOU Guard} & \textbf{Ingress Backpressure} & \textbf{Memory Source of Truth} & \textbf{Code-Drift Guard} \\
\midrule
LangGraph Server~\cite{langchain2024langgraph} & Python/Node + Postgres + Redis & At-least-once node retry & Thread state resume only & Shared worker queue & DB JSON / Vector DB & None \\
OpenHands~\cite{wang2025openhands} & Python + Docker Sandbox Daemon & Episodic action stream & Interactive session prompt & Per-session event loop & Event log + static prompts & None \\
Dify (Self-Hosted)~\cite{dify2024platform} & 6+ Containers (PG, Redis, VecDB, \dots) & Celery task retries & Workflow input pause node & Shared Celery queues & Vector chunks + SQL meta & None \\
Temporal~\cite{temporal2024engine} & Server + Postgres/Cassandra + Worker & Activity retry (app-managed) & Generic workflow signals & Task queues (no IM gate) & N/A (no native KB/LLM) & N/A \\
\midrule
\textbf{\sysname (Ours)} & \textbf{1 Static Go Binary + SQLite (\texttt{0} deps)} & \textbf{3-Phase Outbox (no \texttt{unknown} retry)} & \textbf{SHA-256 \texttt{target\_fingerprint}} & \textbf{0-Token Gate + 3-Lane Pools} & \textbf{Markdown/Git + \texttt{APR} Flywheel} & \textbf{Retrieval $0.7\times$ Demotion} \\
\bottomrule
\end{tabular}%
}
\end{table*}

When an agent daemon operates continuously across multi-user collaboration surfaces, three systemic failure classes emerge that neither stateless prompt wrappers nor conventional microservice workflow engines address cleanly (Table~\ref{tab:comparison}):

\textbf{1. Control-Plane Starvation and Token Amplification ($F_1$).} Enterprise group chats contain high proportions of courtesy acknowledgments (e.g., ``got it'', emoji reactions, bilingual short replies), broadcast announcements, and multi-megabyte stack-trace pastes. Routing every inbound frame into a shared FIFO worker pool or an LLM classifier saturates agent workers, inflates token spend, and queues urgent operator kill-switches (\texttt{/pause}, approval revocations) behind multi-minute agent runs.

\textbf{2. Non-Transactional External Side Effects and Approval TOCTOU ($F_2$).} Unlike internal database rows~\cite{skiadopoulos2022dbos}, external collaboration mutations---posting a group-chat incident report, opening a GitLab/GitHub pull request, or mutating an external issue tracker---cannot be rolled back via two-phase commit~\cite{garciamolina1987sagas,helland2012idempotence}. When a network timeout or process crash occurs after the remote server accepts a request but before the acknowledgment arrives, standard \texttt{at-least-once} retry queues blindly re-execute the action, causing duplicate PRs and group-chat message floods. Worse, human-in-the-loop (HITL) approvals in existing frameworks key decisions solely by an approval ID; if the underlying branch, repository, or prompt drifts between card generation and click resolution, the agent executes an unapproved mutation (a classic TOCTOU vulnerability).

\textbf{3. Ungoverned Memory Drift and Code-Reference Staleness ($F_3$).} Long-lived agents require persistent memory that compounds operational knowledge over time~\cite{park2023generative,packer2023memgpt,gutierrez2024hipporag}. However, allowing agents to write autonomously into opaque vector databases introduces memory poisoning~\cite{greshake2023indirect}, prevents human engineers from auditing notes in standard editors (Obsidian or Git PRs)~\cite{kleppmann2019localfirst}, and continues retrieving obsolete runbooks whose referenced source files have been refactored or deleted.

At the same time, fixing $F_1$--$F_3$ by mandating a heavyweight distributed stack (PostgreSQL, Redis, Celery, Qdrant, and Temporal) breaks progressive disclosure for individual developers who expect a five-minute local setup on a laptop or headless VM.

\textbf{Our Approach.} We design and implement \sysname, an operating-system-inspired~\cite{packer2023memgpt}, pure-Go microkernel that serves both five-minute personal AI twins (\texttt{solo} preset) and governed enterprise R\&D agent fleets (\texttt{team} / \texttt{rd-team} presets) from \emph{one} dependency-free binary (\metricRQFourStrippedBinaryMB{}\,MB stripped, \texttt{CGO\_ENABLED=0}) backed by embedded SQLite~\cite{gaffney2022sqlite}. Our key architectural insight is that \emph{external side-effect reliability and internal long-term memory governance are dual instances of the same state-transition problem}: by building a deterministic Layer-1 governance kernel first, Layer-2 knowledge crystallization can reuse the exact same fingerprint-bound approval state machine and 3-phase Outbox ledger to govern long-term Markdown and Git memory without external middleware.

\textbf{Contributions.} This paper makes four contributions:
\begin{itemize}
  \item \textbf{Always-On Agent Failure Model (\S\ref{sec:model}):} We formalize the operational and adversarial fault taxonomy ($F_1$--$F_3$) for 24/7 multi-surface LLM agents interacting with non-transactional channels, forges, and evolving codebases.
  \item \textbf{Zero-Middleware Reliability Microkernel (\S\ref{sec:kernel}):} We design a single-binary Layer-1 kernel featuring a RE2-safe zero-token Stage-1 admission gate (with \texttt{observe} shadow canarying), a 3-lane priority ingress dispatcher (\texttt{control\_ro}, \texttt{interactive}, \texttt{work}), a channel-agnostic SHA-256 \texttt{target\_fingerprint} approval state machine, and a 3-phase \texttt{EffectRunner} Outbox ledger that isolates deterministic rejections (\texttt{dropped}) from ambiguous failures (\texttt{unknown}) and enforces evidence-gated manual reconciliation.
  \item \textbf{Human-Governed Markdown Knowledge Flywheel (\S\ref{sec:knowledge}):} We introduce a local-first~\cite{kleppmann2019localfirst} dual-mode vault engine (local/Obsidian and isolated Git worktrees) with a pure-Go CJK + ASCII identifier 3-way Fail-Open RRF~\cite{cormack2009rrf} retriever, retrieval-time source-code drift demotion ($0.7\times$), and approval-gated draft promotion and L1 skill graduation.
  \item \textbf{3-Tier Non-Invasive Extensibility \& Empirical Validation (\S\ref{sec:impl}--\S\ref{sec:eval}):} We unify declarative packs (L1), language-agnostic HTTP/\texttt{stdio}/MCP~\cite{anthropic2024mcp} plugins (L2), and compile-time Go SDK composition (L3) with 8-table causal provenance (\texttt{TraceWhy}), language-agnostic JSON conformance suites, and a 3-stage \texttt{FileRole}-aware skill security scanner, empirically validating all six invariants ($I_1$--$I_6$).
\end{itemize}

%% file: sections/02-model.tex
\section{Motivation, System \& Fault Model}
\label{sec:model}

\subsection{Deployment Continuity: From Personal Twin to R\&D Fleet}
Real-world adoption of always-on agents rarely starts with a dedicated Kubernetes cluster; an engineer typically trials a personal knowledge assistant on a workstation and incrementally extends the same workflow to an on-call IM group or Git repository. Existing ecosystems force a discontinuous rewrite between local CLI agents and multi-container enterprise platforms (Table~\ref{tab:comparison}). \sysname bridges both regimes with a single microkernel invariant: \emph{every tenant or individual is an isolated filesystem workspace} (\texttt{config.yaml}, \texttt{.env}, \texttt{agents/}, \texttt{plugins/}, and an embedded SQLite WAL store) supervised independently by the host OS (\texttt{launchd} or \texttt{systemd}) with zero hardcoded tenant identifiers in the binary.

\subsection{System Environment and Non-Transactional Boundary}
An \sysname instance mediates between three trust and consistency domains (Fig.~\ref{fig:arch}):
\begin{enumerate}
  \item \textbf{Untrusted Inbound Surfaces:} Multi-party IM threads (Telegram, Feishu, DingTalk), webhook triggers, tracker polling watchers, and external Git pull request comments. Any inbound payload may contain high-rate conversational noise, duplicate webhook deliveries, arbitrarily large log dumps, or indirect prompt-injection payloads~\cite{greshake2023indirect}.
  \item \textbf{Deterministic Kernel State (ACID Domain):} A local SQLite database operating in Write-Ahead Logging (WAL) mode~\cite{gaffney2022sqlite}, holding canonical tasks, concurrency slots, gate policies, approval records, the Outbox \texttt{effects} ledger, \texttt{deferred\_events}, rebuildable knowledge indexes, and append-only \texttt{audit\_logs}.
  \item \textbf{Non-Transactional External Actuators:} LLM and coding-agent executors (\texttt{openai}, headless \texttt{pi}/\texttt{omp} subprocesses), outbound IM messaging APIs, external issue trackers, and Git forges (GitHub, GitLab, GitCode). Critically, external actuators \emph{do not participate in SQLite transactions} and frequently lack server-side idempotency keys.
\end{enumerate}

\subsection{Operational and Adversarial Fault Model}
We design \sysname to uphold safety and responsiveness under six concrete fault classes observed in 24/7 operation:
\begin{itemize}
  \item \textbf{Ambiguous Network \& Crash Faults ($F_{2a}$):} The host process may crash (\texttt{SIGKILL}, power loss) or suffer a TCP timeout \emph{after} transmitting an outbound HTTP/CLI mutation to an IM channel or Git forge, leaving true remote completion unobservable to the caller.
  \item \textbf{Duplicate Inbound \& Callback Delivery ($F_{2b}$):} Webhook providers re-deliver events across reconnects, and human operators or lagging mobile clients emit concurrent duplicate clicks on interactive approval cards.
  \item \textbf{Post-Approval Target Drift / TOCTOU ($F_{2c}$):} Between the moment an approval card is rendered for a human operator and the moment approval is granted, the target context (e.g., target branch, repository, file comment anchor, or draft reply payload) may change accidentally or maliciously.
  \item \textbf{Transient Read-Dependency Outages ($F_{2d}$):} Upstream read-only dependencies (e.g., querying a tracker or forge to check whether an incident ticket already exists, or calling a remote Embedding API) may timeout or return HTTP~5xx.
  \item \textbf{Conversational Message Storms ($F_1$):} Sudden bursts of long-running agent requests interleaved with high-frequency group-chat acknowledgments and broadcasts arrive simultaneously while an operator attempts to inspect status or pause execution.
  \item \textbf{Untrusted Content, Skill Supply-Chain \& Code Drift ($F_3$):} Inbound messages, retrieved Markdown notes, or third-party agent skills/plugins may embed prompt injections, Forge slash commands (\texttt{/merge}), CLI \texttt{@file} attachment flags, or outdated references to refactored source files.
\end{itemize}

\subsection{Design Goals}
\sysname targets four system goals:
\begin{itemize}
  \item \textbf{$G_1$ (Zero Duplicate Irreversible Effects):} Never automatically re-execute an external side effect whose prior execution state is ambiguous (\texttt{running} or \texttt{unknown}), and reject any approval execution whose target digest no longer matches the approved snapshot.
  \item \textbf{$G_2$ (Millisecond Control-Plane Isolation):} Bound operator control and interactive card latency to low milliseconds regardless of work-queue backlog, while shedding conversational noise at zero LLM token cost.
  \item \textbf{$G_3$ (Human-Owned, Fail-Open Memory):} Keep plain Markdown files as the authoritative knowledge source of truth, ensure vector infrastructure failures never block agent dispatch, and gate all autonomous memory/skill writes behind human approval.
  \item \textbf{$G_4$ (Zero Mandatory Middleware):} Deliver $G_1$--$G_3$ inside a single static \texttt{CGO\_ENABLED=0} binary runnable in under five minutes on macOS or Linux.
\end{itemize}
To operationalize $G_1$--$G_4$, \S\ref{sec:kernel}--\S\ref{sec:impl} enforce six verifiable invariants in order: priority lane isolation and 0-token admission ($I_1$), TOCTOU-resistant fingerprint/mandate approvals ($I_2$), non-retryable uncertain Outbox safety ($I_3$), Markdown-SSOT Fail-Open retrieval with code-drift awareness ($I_4$), approval-gated knowledge crystallization and skill graduation ($I_5$), and untrusted-surface and supply-chain confinement ($I_6$).

%% file: sections/03-kernel.tex
\section{Layer-1: Deterministic Reliability Microkernel}
\label{sec:kernel}

\input{figures/fig1_arch}

Layer~1 of \sysname enforces deterministic intake, scheduling, authorization, and side-effect accounting around untrusted events and non-deterministic executors (Fig.~\ref{fig:arch}). Rather than distributing state across external message brokers and caches, every control-loop invariant is persisted in a single local SQLite WAL store~\cite{gaffney2022sqlite} using bounded microsecond-to-millisecond transactions that never hold locks across network or subprocess I/O.

\subsection{Persistent Dedup, Stage-1 Zero-Token Gate \& Canarying}
\label{sec:admission}

\textbf{Restart-Safe Inbound Deduplication.} In-memory LRU caches lose webhook idempotency keys across daemon restarts or OS upgrades, turning reconnect catch-up bursts into duplicate agent runs. \sysname persists a composite key $\texttt{dedup\_key} = \text{channel} \parallel \text{``:''} \parallel \text{event\_id}$ with an expiration horizon (\texttt{dedup\_ttl}, default 24\,h) in \texttt{inbound\_dedup} before routing begins.

\textbf{Stage-1 Deterministic Zero-Token Filter.} Prior to invoking any paid LLM classifier or executor, accepted events traverse a pure-Go, linear-time ($O(|x|)$) RE2 admission filter (\texttt{internal/kernel/intake}). While disabled by default in \texttt{solo} direct-message mode to preserve conversational passthrough, enabling \texttt{admission} in multi-user group channels enforces four deterministic rules (whilst unconditionally bypassing operator control commands such as \texttt{/status} or \texttt{/pause}):
\begin{enumerate}
  \item \emph{Courtesy Acknowledgment Drop (\texttt{pure\_ack}):} Normalizes punctuation and Unicode skin-tone modifiers, dropping standalone acknowledgments across English, CJK, and emoji vocabularies (e.g., ``got it'', ``+1'', ``\texttt{ok}'', thumbs-up reactions) when no prefix command is present.
  \item \emph{Sub-Threshold Noise (\texttt{min\_length}):} Drops unaddressed single-character or punctuation fragments below a configurable rune threshold.
  \item \emph{Unaddressed Broadcasts (\texttt{broadcast\_notice}):} Drops system notices and configurable RE2 \texttt{ignore\_patterns} unless the message explicitly mentions an agent alias or route prefix.
  \item \emph{Archival Prompt Truncation (\texttt{max\_inline\_chars}):} Bounds oversized log or stack-trace pastes (default 16\,KiB) inside the LLM prompt while archiving the raw payload to \texttt{data/resources/<req\_id>.txt} for on-demand tool inspection, preventing context-window explosions.
\end{enumerate}

\textbf{Shadow Canarying (\texttt{observe}) and Hook Short-Circuiting.} Onboarding an autonomous agent into an active engineering group chat carries high blast-radius risk. \sysname supports per-agent \texttt{admission\_mode: observe}: the kernel executes deduplication, Stage-1 filtering, \texttt{before\_route} governance hooks, and layered route resolution, recording the matched rule and target agent into \texttt{audit\_logs} (\texttt{event.observe\_shadow}) while suppressing all executor calls and external replies. Furthermore, mounted \texttt{sdk.Hook} plugins may return \texttt{ShortCircuit: true} (e.g., fast deterministic replies or custom semantic coalescing) or \texttt{OverrideAgent} without raising error faults.

\subsection{Three-Lane Priority Ingress, Mailboxes \& Coalescing (Invariant \texorpdfstring{$I_1$}{I1})}
\label{sec:dispatcher}

Filtering noise alone does not prevent head-of-line blocking when legitimate multi-minute coding or triage tasks arrive in bursts ($F_1$). \sysname's \texttt{IngressDispatcher} classifies every inbound event via a read-only route pass into three isolated, bounded worker pools:
\begin{itemize}
  \item \textbf{\texttt{LaneControlRO}} (default 2 workers, queue 32): Read-only inspection commands (\texttt{/status}, \texttt{/help}, \texttt{/approvals}) that execute against local SQLite state in sub-millisecond time.
  \item \textbf{\texttt{LaneInteractive}} (default 2 workers, queue 64): Interactive approval card callbacks and state-mutating operator controls (\texttt{/pause}, \texttt{/resume}, \texttt{/gate}), ensuring human kill-switches preempt work backlogs.
  \item \textbf{\texttt{LaneWork}} (configurable $W$ regular workers plus $+1$ human-priority express slot, queue 64): LLM and CLI agent dispatches. Within \texttt{LaneWork}, events sharing a $(\text{channel}, \text{thread\_id})$ tuple serialize through a per-thread FIFO \texttt{threadMailbox} with optional debounce batching (up to 8 rapid-fire utterances coalesced into one turn), whereas independent threads execute concurrently.
\end{itemize}

When \texttt{LaneWork} saturates beyond its submit timeout or enters graceful maintenance draining (\texttt{EnterMaintenance}), overflow work events are serialized into SQLite \texttt{deferred\_events} rather than dropped or blocking \texttt{LaneControlRO} and \texttt{LaneInteractive}. To curb duplicate incident bursts across multiple group-chat reporters, \sysname's \texttt{StormCoalescer} computes normalized incident signatures and Jaccard token overlap to attach concurrent followers onto a single in-flight leader execution, broadcasting one consolidated outcome once completed (Invariant~$I_1$).

\subsection{Channel-Agnostic Fingerprint \& Mandate Approvals}
\label{sec:approvals}

\input{figures/fig2_outbox_fsm}

Hardcoding vendor-specific card callbacks (such as Feishu Card~2.0 JSON or Telegram inline callback payloads) inside governance logic locks HITL policies to a single messaging platform. \sysname decouples presentation from authorization by persisting every gated operation---task dispatches (\texttt{task\_dispatch}), external reply drafts (\texttt{draft\_reply}), tool resumptions (\texttt{tool\_approval}), knowledge promotions (\texttt{kb\_promote}), and skill graduations (\texttt{kb\_graduate})---as a canonical row in SQLite \texttt{approvals} (Fig.~\ref{fig:outbox_fsm}).

\textbf{Target Fingerprint and Mandate Binding (Invariant $I_2$).} Upon creation, \sysname captures the active policy snapshot (\texttt{PolicyVersion} and \texttt{MandateBasisJSON}) and computes a deterministic 128-bit hex digest over all security-relevant target attributes (excluding volatile fields such as \texttt{request\_id}):
\begin{equation}
\label{eq:fingerprint}
\begin{aligned}
f_{\text{target}} = \mathrm{SHA256}\bigl(&k \parallel a \parallel \tau \parallel c \parallel r \parallel b \\
&\parallel \mathrm{SHA256}(p)\bigr)_{[0..15]}
\end{aligned}
\end{equation}
where $k$ denotes approval kind, $a$ target agent, $\tau$ task ID, $c$ destination chat/file/comment anchor, $(r,b)$ repository and branch, and $p$ the normalized prompt or draft body.

Any surface---rich interactive IM cards (\texttt{sdk.InteractiveChannel}), the embedded Web Console, or headless CLI (\sysbin \texttt{approval approve})---normalizes operator decisions into \texttt{sdk.ActionEvent}. Resolution enforces three invariants:
\begin{enumerate}
  \item \emph{Immutable Actor Identity:} Authorization checks \texttt{act.ActorID} against configured \texttt{gate.owner\_ids}, trusting only immutable platform user IDs and never mutable display names.
  \item \emph{Constant-Time TOCTOU Verification:} When the caller or target re-verifier supplies \texttt{expected\_fingerprint} reflecting current target state, \texttt{HandleAction} compares it in constant time against stored $f_{\text{target}}$. Any post-approval drift aborts before state transition with \texttt{ErrFingerprintMismatch} (\texttt{4006}) and logs an audit denial.
  \item \emph{Atomic Single-Winner Transition \& Pre-Send Mandate Revalidation:} State transitions execute via \texttt{UPDATE approvals SET status = ? WHERE id = ? AND status = 'pending'}. Concurrent button clicks receive an idempotent \texttt{already\_decided} outcome without re-invoking downstream actuators. Immediately prior to any outbound reply or actuator invocation, \texttt{RevalidatePreSend\allowbreak Mandate} recomputes a SHA-256 \texttt{RouteMandate} digest over live config and gate state, blocking stale in-flight tasks if an operator paused the workspace or switched the route to \texttt{observe}. For recurring low-risk tool actions, operators may explicitly choose \texttt{approve\_similar} to persist a scoped, revocable allowlist rule (\texttt{approval\_allow\_rules}) bounded by agent, action kind, tool pattern, and maximum risk tier.
\end{enumerate}

\subsection{Three-Phase Non-Retryable-Uncertain Outbox Ledger}
\label{sec:outbox}

Conventional microservice outboxes~\cite{garciamolina1987sagas} assume downstream consumers are idempotent, continuously retrying any unacknowledged message (\texttt{at-least-once}). In agentic collaboration, however, re-sending an unacknowledged group-chat broadcast or pull-request creation causes severe user-visible duplication ($F_2$)~\cite{helland2012idempotence}.

\sysname routes all irreversible external mutations---including post-approval dispatches keyed by $\texttt{approval:} \parallel \text{id} \parallel \text{``:''} \parallel f_{\text{target}}$---through \texttt{execrt.EffectRunner} (Fig.~\ref{fig:outbox_fsm}), enforcing a strict three-phase transaction boundary over \texttt{effects(effect\_kind, idempotency\_key)}:
\begin{itemize}
  \item \textbf{Phase 1 (Short-TX \texttt{ReserveEffect}):} Inside a brief SQLite write transaction, inspect \texttt{(effect\_kind, idempotency\_key)}. If \texttt{succeeded}, short-circuit immediately and return cached \texttt{result\_json}. If \texttt{running} or \texttt{unknown}, \emph{abort immediately} with \texttt{ErrEffectUncertain} (\texttt{4005}). If \texttt{dropped}, permit re-reservation only when \texttt{AllowRetryDropped} is enabled and $\text{attempt\_count} < \text{max\_attempts}$, appending prior failure metadata to \texttt{prior\_dropped\_audit}. Otherwise, atomically transition to \texttt{running}, increment \texttt{attempt\_count}, and commit.
  \item \textbf{Phase 2 (Lock-Free External Execution):} Execute the HTTP, CLI, or Git mutation outside any database transaction, eliminating SQLite write-lock contention during slow remote calls.
  \item \textbf{Phase 3 (Short-TX \texttt{FinalizeEffect}):} Open a bounded (5\,s) finalization transaction: map confirmed 2xx completion to \texttt{succeeded}; map deterministic pre-commit rejections (e.g., HTTP 400/422 validation errors wrapped as \texttt{ErrEffectRejected} \texttt{4004}) to \texttt{dropped}; and map all ambiguous failures (TCP timeouts, dropped connections, HTTP 5xx, panics, or crashes that skip Phase~3) to \texttt{unknown} (\texttt{ErrEffectUncertain}).
\end{itemize}

\textbf{Safety \& Retention Properties (Invariant $I_3$).} Because Phase~1 commits \texttt{running} to WAL storage \emph{before} Phase~2 transmits bytes over the network, and neither \texttt{running} nor \texttt{unknown} permits automatic reservation, \texttt{EffectRunner} guarantees \emph{at-most-once automatic external execution} across arbitrary crash-restart cycles and network partitions. Furthermore, the built-in 0-Token retention job (\texttt{data\_retention\_pruner}) permanently hardcodes \texttt{WHERE status NOT IN ('running', 'unknown')} in its SQL deletion predicate, ensuring uncertain effects survive indefinitely until an authorized operator inspects causal evidence and runs \sysbin \texttt{effect reconcile <id> -{}-to succeeded|dropped} with a non-empty \texttt{-{}-evidence} rationale (writing an immutable audit trail).

Complementing outbound safety, when an \emph{inbound} handler cannot verify read-only external state due to a transient dependency outage ($F_{2d}$), \sysname enqueues the normalized event into \texttt{deferred\_events} (deduplicated on \texttt{UNIQUE(source, external\_event\_id)}) rather than risking duplicate ticket creation. A unified 0-Token \texttt{scheduler.Runner}---featuring single-flight overlap guards, \texttt{sync\_cursors} freshness watermarks audited by \sysbin \texttt{doctor}, and 12-hour \texttt{alert\_cooldowns}---replays deferred events once upstream health probes recover.

%% file: figures/fig1_arch.tex
\begin{figure*}[t]
\centering
\resizebox{0.99\textwidth}{!}{%
\begin{tikzpicture}[
  font=\sffamily\footnotesize,
  >=Latex,
  box/.style={draw=xtborder, rounded corners=2.5pt, thick, align=center, minimum height=0.78cm, inner sep=4.5pt, fill=white},
  kbox/.style={box, fill=xtblue!9, draw=xtblue!80!black},
  mbox/.style={box, fill=xtteal!9, draw=xtteal!80!black},
  pbox/.style={box, fill=xtamber!12, draw=xtamber!85!black},
  sbox/.style={box, fill=xtgray, draw=xtborder},
  arr/.style={->, thick, draw=black!75},
  darr/.style={<->, thick, draw=xtblue!80!black}
]

\node[sbox, minimum width=3.1cm] (in1) at (0, 2.2) {IM Channels \& Cards\\{\scriptsize (Telegram / Feishu / DingTalk)}};
\node[sbox, minimum width=3.1cm] (in2) at (0, 0.7) {CLI \& Web Control\\{\scriptsize (\sysbin \texttt{chat} / \texttt{serve -{}-web})}};
\node[sbox, minimum width=3.1cm] (in3) at (0,-0.8) {0-Token Scheduler\\{\scriptsize (Reconcile / Watch / Prune)}};
\node[draw=xtborder, dashed, rounded corners=4pt, inner sep=6pt, fit=(in1)(in2)(in3), label={[font=\sffamily\bfseries\scriptsize]above:Inbound Surfaces}] (ingrp) {};

\node[kbox, minimum width=3.15cm] (k1) at (4.55, 1.95) {\textbf{1. Dedup \& Stage-1}\\{\scriptsize \texttt{inbound\_dedup} + RE2}\\{\scriptsize 0-Token Gate / \texttt{observe}}};
\node[kbox, minimum width=3.15cm] (k2) at (8.45, 1.95) {\textbf{2. 3-Lane Dispatcher}\\{\scriptsize \texttt{control\_ro} $\mid$ \texttt{interactive}}\\{\scriptsize \texttt{work} (+1 Express Slot)}};
\node[kbox, minimum width=3.15cm] (k3) at (12.35, 1.95) {\textbf{3. Approval Machine}\\{\scriptsize \texttt{target\_fingerprint}}\\{\scriptsize + \texttt{MandateBasisJSON}}};
\node[kbox, minimum width=3.15cm] (k4) at (16.25, 1.95) {\textbf{4. 3-Phase Outbox}\\{\scriptsize \texttt{EffectRunner} (\texttt{effects})}\\{ \scriptsize Blocks \texttt{unknown} Retry}};

\node[kbox, minimum width=9.6cm, minimum height=0.66cm, fill=xtblue!5] (kstore) at (7.80, 0.62) {\textbf{Embedded SQLite WAL Store + \texttt{TraceWhy} Causal Provenance}\\{\scriptsize (\texttt{tasks}, \texttt{approvals}, \texttt{effects}, \texttt{deferred\_events}, \texttt{audit\_logs}, \texttt{usage\_logs})}};
\node[kbox, minimum width=4.4cm, minimum height=0.66cm, fill=xtred!8, draw=xtred!80!black] (kguard) at (15.60, 0.62) {\textbf{Defense-in-Depth ($I_6$)}\\{\scriptsize Dynamic Fences + 3-Stage Skill Audit}};

\node[draw=xtblue!80!black, thick, rounded corners=4pt, inner sep=7pt, fit=(k1)(k4)(kstore)(kguard), label={[font=\sffamily\bfseries\scriptsize, text=xtblue!85!black]above:Layer 1: Zero-Middleware Deterministic Reliability Microkernel (Pure Go, \texttt{CGO\_ENABLED=0})}] (l1grp) {};

\node[mbox, minimum width=3.95cm] (m1) at (5.00,-1.55) {\textbf{Dual VaultProvider}\\{\scriptsize Mode A: Local / Obsidian}\\{\scriptsize Mode B: Git Worktree}};
\node[mbox, minimum width=4.35cm] (m2) at (10.40,-1.55) {\textbf{3-Way Fail-Open RRF}\\{\scriptsize CJK+ASCII FTS5 + Exact}\\{\scriptsize + Vector + \texttt{CodeDrift} ($0.7\times$)}};
\node[mbox, minimum width=4.25cm] (m3) at (15.70,-1.55) {\textbf{Governed Crystallization}\\{\scriptsize Redacted \texttt{kb\_drafts} $\rightarrow$ \texttt{APR}}\\{\scriptsize WikiLink Rewrite \& Skill Grad}};

\node[draw=xtteal!80!black, thick, rounded corners=4pt, inner sep=7pt, fit=(m1)(m2)(m3), label={[font=\sffamily\bfseries\scriptsize, text=xtteal!85!black]below:Layer 2: Human-Governed Markdown-First Knowledge Flywheel (\texttt{internal/knowledge})}] (l2grp) {};

\node[pbox, minimum width=3.35cm] (out1) at (20.70, 2.2) {\textbf{3-Tier Extensions}\\{\scriptsize L1 Pack $\mid$ L2 HTTP/\texttt{stdio}/MCP}\\{\scriptsize L3 Compiled \texttt{pkg/sdk}}};
\node[sbox, minimum width=3.35cm] (out2) at (20.70, 0.7) {\textbf{LLM / CLI Executors}\\{\scriptsize (\texttt{openai}, \texttt{pi}/\texttt{omp}, \texttt{stdin}-piped)}};
\node[sbox, minimum width=3.35cm] (out3) at (20.70,-0.8) {\textbf{External Projections}\\{\scriptsize (GitHub/GitLab/GitCode, IM)}};

\draw[arr] (ingrp.east |- k1.west) -- (k1.west);
\draw[arr] (k1) -- (k2);
\draw[arr] (k2) -- (k3);
\draw[arr] (k3) -- (k4);
\draw[darr] (m1) -- (m2);
\draw[arr] (m2) -- (m3);

\draw[arr, draw=xtteal!80!black] (m2.north) -- node[left, font=\sffamily\scriptsize] {Pre-Dispatch / \texttt{kb\_\_*}} (m2.north |- l1grp.south);
\draw[arr, draw=xtblue!80!black] ([xshift=-0.9cm]m3.north) -- node[left, font=\sffamily\scriptsize] {\texttt{kb\_promote}} ([xshift=-0.9cm]m3.north |- l1grp.south);
\draw[arr, draw=xtblue!80!black] ([xshift=1.1cm]m3.north |- l1grp.south) -- node[right, font=\sffamily\scriptsize] {\texttt{kb.git\_publish}} ([xshift=1.1cm]m3.north);

\draw[arr] (l1grp.east |- out1.west) -- (out1.west);
\draw[arr] (l1grp.east |- out2.west) -- (out2.west);
\draw[arr] (l1grp.east |- out3.west) -- (out3.west);

\end{tikzpicture}%
}
\caption{\sysname two-layer microkernel architecture. Layer~1 enforces zero-token Stage-1 admission, 3-lane priority ingress, TOCTOU-resistant fingerprint approvals, and a 3-phase Outbox side-effect ledger inside a single static Go binary with embedded SQLite. Layer~2 builds a governed Markdown/Git knowledge flywheel directly atop Layer~1's approval and Outbox primitives.}
\label{fig:arch}
\end{figure*}
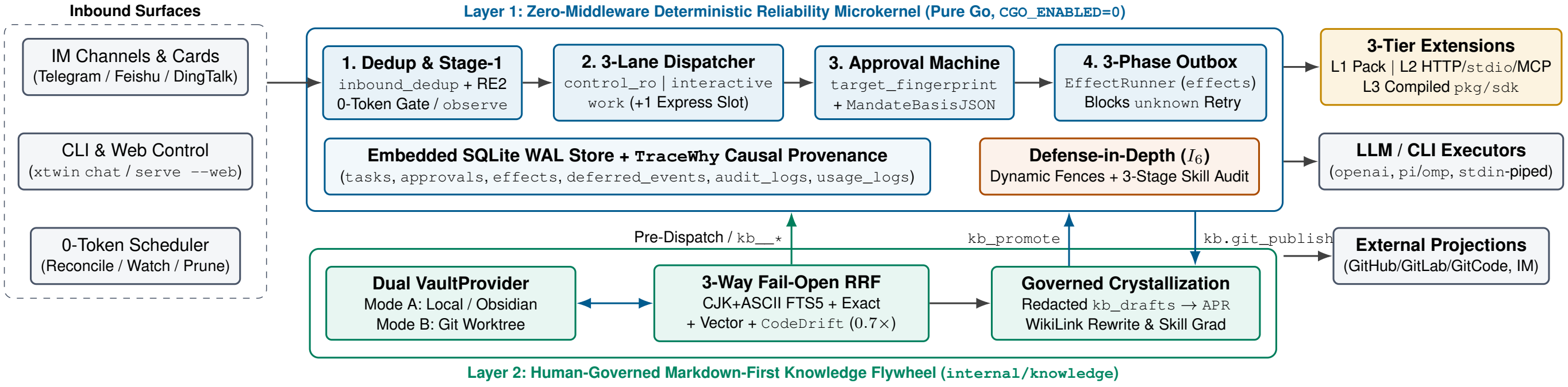

%% file: figures/fig2_outbox_fsm.tex
\begin{figure}[t]
\centering
\resizebox{0.99\columnwidth}{!}{%
\begin{tikzpicture}[
  font=\sffamily\scriptsize,
  >=Latex,
  st/.style={draw=xtborder, rounded corners=3pt, thick, align=center, minimum height=0.68cm, minimum width=2.45cm, inner sep=3.5pt, fill=white},
  tx/.style={st, fill=xtblue!10, draw=xtblue!80!black},
  ok/.style={st, fill=xtteal!14, draw=xtteal!80!black},
  drop/.style={st, fill=xtamber!15, draw=xtamber!85!black},
  unc/.style={st, fill=xtred!14, draw=xtred!85!black},
  arr/.style={->, thick, draw=black!80}
]

\node[tx] (apr) at (0, 2.75) {\textbf{Approval \texttt{pending}}\\{\tiny \texttt{fp = SHA256(target)}}};
\node[ok] (aprok) at (4.15, 2.75) {\textbf{Approval \texttt{approved}}\\{\tiny Constant-Time \texttt{fp} Match}};
\node[unc, minimum width=2.25cm] (aprej) at (8.15, 2.75) {\textbf{Abort (\texttt{4006})}\\{\tiny \texttt{ErrFingerprintMismatch}}};

\node[tx] (res) at (0, 1.25) {\textbf{Phase 1: Short TX}\\{\tiny \texttt{ReserveEffect} $\rightarrow$ \texttt{running}}};
\node[st, dashed, fill=xtgray] (io) at (4.15, 1.25) {\textbf{Phase 2: Outside TX}\\{\tiny Lock-Free External I/O}};

\node[drop] (drp) at (0,-0.45) {\textbf{\texttt{dropped} (\texttt{4004})}\\{\tiny Pre-Commit 4xx Reject}};
\node[ok] (succ) at (4.15,-0.45) {\textbf{\texttt{succeeded}}\\{\tiny Cached \texttt{result\_json}}};
\node[unc, minimum width=2.25cm] (unk) at (8.15,-0.45) {\textbf{\texttt{unknown} (\texttt{4005})}\\{\tiny Timeout / Crash / 5xx}};

\node[tx, minimum width=4.0cm] (rec) at (4.15,-1.95) {\textbf{\texttt{ReconcileEffect(evidence, actor)}}\\{\tiny Non-Empty Evidence + Immutable Audit}};

\draw[arr] (apr) -- node[above, font=\sffamily\tiny] {\texttt{fp == expected}} (aprok);
\draw[arr, draw=xtred!85!black] (apr.north) to[out=18,in=162] node[above, font=\sffamily\tiny] {\texttt{fp != expected} (TOCTOU Drift)} (aprej.north);
\draw[arr] (aprok.south west) -- node[above left, font=\sffamily\tiny, pos=0.48] {\texttt{key=approval:ID:fp}} (res.north east);
\draw[arr] (res) -- node[above, font=\sffamily\tiny] {TX Commit} (io);

\draw[arr, draw=xtamber!85!black] (io.south west) -- node[above left, font=\sffamily\tiny, pos=0.45] {4xx Reject} (drp.north east);
\draw[arr, draw=xtteal!80!black] (io.south) -- node[right, font=\sffamily\tiny, pos=0.48] {2xx ACK} (succ.north);
\draw[arr, draw=xtred!85!black] (io.south east) -- node[above right, font=\sffamily\tiny, pos=0.45] {Timeout / Crash} (unk.north west);

\draw[arr, dashed] (drp.north) -- node[left, font=\sffamily\tiny] {Opt-in Retry} (res.south);
\draw[arr, draw=xtred!85!black] ([yshift=0.16cm]unk.east) .. controls +(0.65,0.32) and +(0.65,-0.32) .. node[right, font=\sffamily\tiny, align=left] {Auto-Retry\\Blocked!} ([yshift=-0.16cm]unk.east);

\draw[arr] (unk.south) |- (rec.east);
\draw[arr, draw=xtteal!80!black] (rec.north) -- node[right, font=\sffamily\tiny] {\texttt{to=succeeded}} (succ.south);
\draw[arr, draw=xtamber!85!black] (rec.west) -| node[below, font=\sffamily\tiny, pos=0.28] {\texttt{to=dropped}} (drp.south);

\end{tikzpicture}%
}
\caption{Coupled TOCTOU-resistant approval verification and 3-phase \texttt{EffectRunner} Outbox state machine. Unlike \texttt{at-least-once} queues, \texttt{running}/\texttt{unknown} records reject automatic replay and retention pruning until operator-evidenced reconciliation.}
\label{fig:outbox_fsm}
\end{figure}
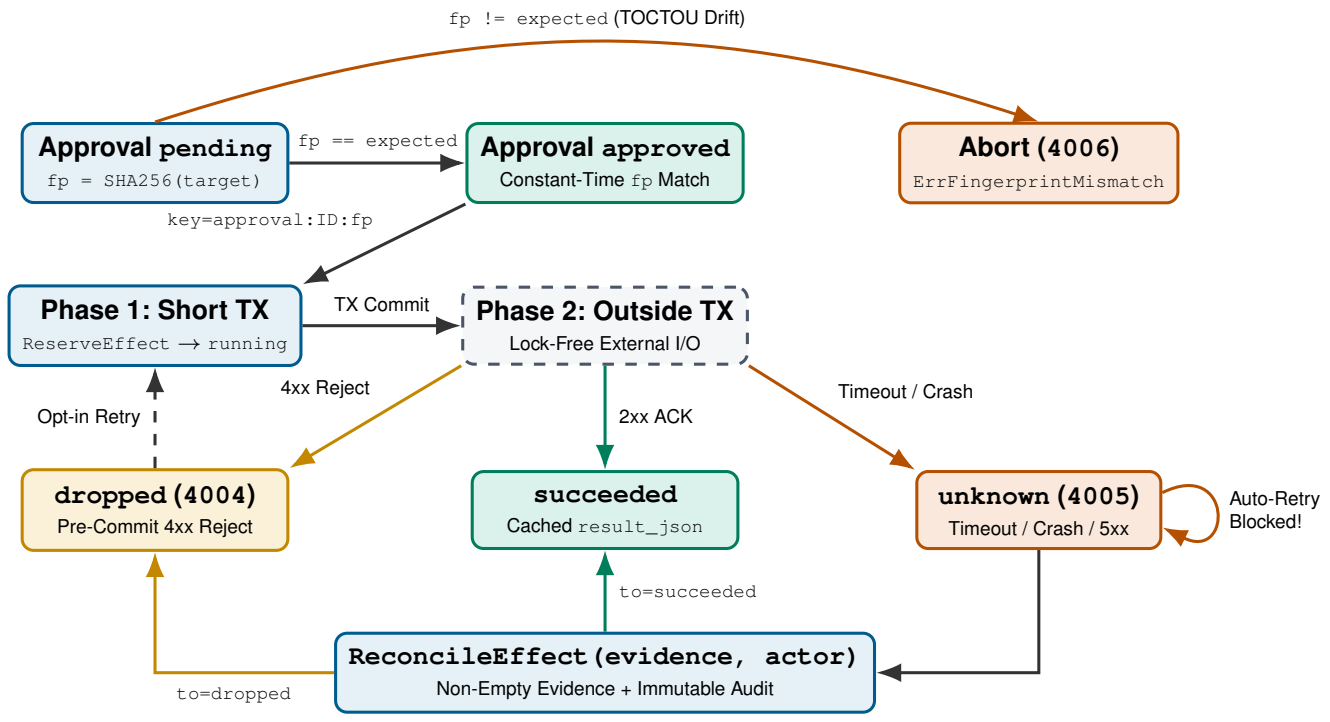

%% file: sections/04-knowledge.tex
\section{Layer-2: Governed Markdown Knowledge Flywheel}
\label{sec:knowledge}

\input{figures/fig3_kb_flywheel}

Stateless reliability alone is insufficient for a long-lived digital twin or R\&D teammate: an agent that forgets every resolved incident repeats costly investigation mistakes, whereas an agent that writes unverified summaries straight into a vector database rapidly poisons its own future context ($F_3$). Layer~2 (\texttt{internal/knowledge}) resolves this tension by combining local-first plain-Markdown ownership~\cite{kleppmann2019localfirst} with a pure-Go Fail-Open hybrid retriever and a crystallization loop governed by Layer~1's exact approval and Outbox state machines (Fig.~\ref{fig:kb_flywheel}).

\subsection{Local-First Dual-Mode \texttt{VaultProvider}}
\label{sec:vault}

\sysname treats human-readable Markdown files---never opaque database blobs---as the single source of truth; SQLite tables (\texttt{kb\_notes}, \texttt{kb\_notes\_fts}, \texttt{kb\_embeddings}, \texttt{kb\_telemetry}, and \texttt{kb\_drafts}) act strictly as rebuildable indexes and governance ledgers. Documents carry a minimal 8-field YAML frontmatter contract (\texttt{title}, \texttt{status}, \texttt{curation\_tier}, \texttt{tags}, \texttt{summary}, \texttt{valid\_until}, \texttt{superseded\_by}, \texttt{source\_refs}/\texttt{code\_refs}); an order-preserving parser retains all user-defined attributes (such as Obsidian \texttt{aliases} or \texttt{cssclasses}) verbatim across metadata updates.

Storage differences are abstracted behind \texttt{VaultProvider}:
\begin{itemize}
  \item \textbf{Mode A (\texttt{local} / Obsidian Vault):} Performs fast incremental sync by skipping files with unchanged $(\texttt{file\_mtime\_ns}, \texttt{content\_sha256})$. All reads and writes enforce symlink-resolved path confinement inside \texttt{root\_path}, committing mutations via same-directory temporary file write, \texttt{fsync}, and atomic \texttt{os.Rename}.
  \item \textbf{Mode B (\texttt{git} Collaborative Repository):} Executes 0-Token periodic \texttt{git fetch} and commit-diff indexing inbound. Every outbound mutation executes inside an isolated temporary \texttt{git worktree} (with \texttt{GIT\_TERMINAL\_PROMPT=0} and \texttt{core.hooksPath=/dev/null} to neutralize malicious repository hooks) wrapped inside Layer~1's Outbox (\texttt{effect\_kind = "kb.git\_publish"}). By default (\texttt{pr\_branch}), writes push a dedicated branch and invoke \texttt{sdk.Forge} to open a reviewable pull/merge request; in fast-path \texttt{direct\_push} mode, non-fast-forward conflicts retry up to three times before automatically falling back to \texttt{pr\_branch}. Forced pushes (\texttt{-{}-force}) are prohibited in code.
\end{itemize}

\subsection{Bilingual 3-Way Fail-Open RRF \& Code-Drift Demotion}
\label{sec:search}

Enterprise R\&D notes routinely mix unsegmented Chinese/Japanese/Korean (CJK) prose with punctuation-sensitive ASCII identifiers (e.g., \texttt{ErrEffectUncertain}, \texttt{busy\_timeout}, \texttt{HTTP-502}, \texttt{internal/store/effects.go}). Standard SQLite FTS5 \texttt{unicode61} tokenization exhibits two severe blind spots in this setting: (1)~contiguous CJK clauses without spaces are indexed as a single monolithic token, yielding zero recall when queries phrase questions differently, and (2)~\texttt{unicode61} lacks code-aware identifier normalization: it cannot decompose \texttt{CamelCase} symbols (e.g., \texttt{ErrEffectUncertain}, \texttt{BusyTimeout}) or unify them with \texttt{snake\_case} (\texttt{busy\_timeout}), \texttt{kebab-case} (\texttt{busy-timeout}), and fused variants across source code and configuration runbooks. Conversely, pure dense vector embeddings capture broad topical paraphrases but suffer from semantic crowding when dozens of runbooks share the same subsystem vocabulary.

\textbf{Pure-Go Bilingual Tokenizer.} Before populating \texttt{kb\_notes\_fts} (compiled natively in pure-Go \texttt{modernc.org/sqlite} with zero C dependencies), \sysname pre-tokenizes fields using \texttt{knowledge.Tokenize}: contiguous Han rune runs are split around greedy longest-match grammatical particles and expanded into overlapping CJK 2-grams and 3-grams (preserving isolated single-character technical nouns), while ASCII identifiers emit the lowercased full token, bidirectional \texttt{-}$\leftrightarrow$\texttt{\_} variants, separator-fused forms, and CamelCase subtokens.

\textbf{Fail-Open Three-Way RRF and Code-Drift Scoring.} At query time, \sysname first applies hard SQL governance filters excluding notes with $\texttt{status} \in \{\texttt{archived}, \texttt{superseded}\}$, expired notes ($\texttt{valid\_until} < \text{today}$), and unreviewed $\texttt{curation\_tier} = \texttt{raw\_candidate}$ drafts. Surviving candidates are scored across three retrieval legs---field-weighted FTS5 BM25~\cite{robertson2009bm25} ($\text{fts}$), exact identifier/path/tag matching ($\text{exact}$), and optional dense cosine similarity over cached float32 \texttt{kb\_embeddings} ($\text{vec}$)---using Reciprocal Rank Fusion~\cite{cormack2009rrf} modulated by retrieval-time source-code drift detection (Invariant $I_4$):
\begin{equation}
\label{eq:rrf}
\begin{aligned}
S(d, q) = \delta_{\text{code}}(d) \cdot \Biggl(
  &\sum_{m \in \{\text{fts}, \text{exact}, \text{vec}\}} \frac{\mathbb{I}[r_m(d) > 0]}{k + r_m(d)} \\
  &+ \beta_{\text{exact}}(d) + \beta_{\text{path}}(d) + \beta_{\text{gov}}(d)
\Biggr)
\end{aligned}
\end{equation}
where $k = 60$, $r_m(d)$ is document $d$'s 1-based rank in leg $m$, $\beta_{\text{exact}}$ and $\beta_{\text{path}}$ reward exact symbol and relative-path stem matches, and $\beta_{\text{gov}}$ prioritizes \texttt{published} notes over curated drafts (which receive a mandatory \texttt{[Draft]} verification banner).

Crucially, Layer~2 introduces two production safeguards:
\begin{enumerate}
  \item \emph{Strict Fail-Open Vector Degradation:} Embedding calls enforce a tight per-request timeout. If no embedding provider is configured, the monthly token budget is exhausted, or the remote embedding endpoint times out or drops connections, \texttt{runVectorLeg} sets \texttt{VectorFallback = true} and evaluates Eq.~\eqref{eq:rrf} over $\{\text{fts}, \text{exact}\}$ with zero error propagation to the active conversation.
  \item \emph{Retrieval-Time Code-Drift Demotion ($\delta_{\text{code}}$):} Runbooks frequently decay when engineers refactor packages. When workspace \texttt{codeRoots} are configured, \texttt{Searcher} extracts inline backticked file paths and frontmatter \texttt{code\_refs} from top candidates and checks their existence against the live repository tree. Any note referencing missing source paths receives $\delta_{\text{code}}(d) = 0.7$ (versus $1.0$ when valid) and an injected warning banner (\texttt{Referenced code paths changed; verify current source}), preventing agents from blindly following obsolete file paths.
\end{enumerate}

\subsection{Governed Crystallization and L1 Skill Graduation}
\label{sec:crystallize}

Knowledge enters \sysname workflows through pre-dispatch fenced context injection (top-$K$ notes capped at 2,400 characters) and built-in MCP-compatible tools (\texttt{kb\_\_search}, \texttt{kb\_\_read}, \texttt{kb\_\_propose\_draft}). When an agent or operator proposes new operational knowledge (Invariant $I_5$, Fig.~\ref{fig:kb_flywheel}):
\begin{enumerate}
  \item The payload passes deterministic secret scrubbing (\texttt{RedactSecrets}) and lexical overlap detection against existing notes to surface update-vs.-create candidates.
  \item The draft is written exclusively to \texttt{00-Drafts/} (marked \texttt{status: draft} and \texttt{curation\_tier: raw\_candidate}), invisible to default pre-dispatch injection, and registered in \texttt{kb\_drafts}.
  \item \sysname issues a standard Layer-1 approval (\texttt{kind = "kb\_promote"}) bound to the draft's SHA-256 \texttt{target\_fingerprint}.
  \item Once approved by an operator, \texttt{VaultProvider.\allowbreak ApplyMutations} promotes the note into \texttt{01-Notes/} (\texttt{status: published}) and atomically rewrites affected \texttt{[[wikilink]]} references across the vault so cross-note links never break (verified continuously by \sysbin \texttt{kb lint}).
\end{enumerate}
For battle-tested procedural runbooks, \texttt{kb\_telemetry} tracks distinct \texttt{request\_id} retrieval hits; once a published note reaches the Rule-of-Three threshold ($\ge 3$ distinct requests), \sysname runs \texttt{SkillsFTSIndex} overlap checks against existing skills and queues a second approval kind (\texttt{kb\_graduate}) to graduate the note into a declarative L1 \texttt{SKILL.md} pack---omitting wildcard \texttt{attach\_to} bindings by default so graduated skills attach only to explicitly authorized specialist agents.

%% file: figures/fig3_kb_flywheel.tex
\begin{figure}[t]
\centering
\resizebox{0.99\columnwidth}{!}{%
\begin{tikzpicture}[
  font=\sffamily\scriptsize,
  >=Latex,
  nd/.style={draw=xtborder, rounded corners=3pt, thick, align=center, minimum height=0.60cm, minimum width=2.45cm, inner sep=3pt, fill=white},
  knd/.style={nd, fill=xtblue!10, draw=xtblue!80!black},
  mnd/.style={nd, fill=xtteal!10, draw=xtteal!80!black},
  gnd/.style={nd, fill=xtamber!13, draw=xtamber!85!black},
  arr/.style={->, thick, draw=black!80}
]

\node[nd, fill=xtgray] (cap) at (0, 1.55) {\textbf{1. Insight Capture}\\{\tiny \texttt{/remember} or \texttt{kb\_\_propose\_draft}}};
\node[gnd] (red) at (3.75, 1.55) {\textbf{2. Redact \& Overlap}\\{\tiny Secret Scrub + Lexical Diff}};

\node[mnd] (stg) at (3.75, 0.40) {\textbf{3. Draft Staging}\\{\tiny \texttt{00-Drafts/} (\texttt{raw\_candidate})}};
\node[knd] (apr) at (0, 0.40) {\textbf{4. Fingerprint Gate}\\{\tiny \texttt{APR (kb\_promote / graduate)}}};

\node[knd] (mut) at (0,-0.75) {\textbf{5. Atomic Writeback}\\{\tiny Local \texttt{fsync+rename} or}\\{\tiny Outbox Git Worktree PR}};
\node[mnd] (idx) at (3.75,-0.75) {\textbf{6. Markdown SSOT \& RRF}\\{\tiny WikiLink Rewrite + \texttt{CodeDrift} ($0.7\times$)}};

\draw[arr] (cap) -- (red);
\draw[arr] (red) -- (stg);
\draw[arr] (stg) -- (apr);
\draw[arr] (apr) -- (mut);
\draw[arr] (mut) -- (idx);

\draw[arr, dashed, draw=xtteal!80!black, rounded corners=6pt]
  (idx.east) -- ++(0.42,0) |- ($(cap.north)+(0,0.42)$)
  node[pos=0.75, above, font=\sffamily\tiny] {Fail-Open Context Injection (\texttt{Pre-Dispatch} / \texttt{kb\_\_*}) $\rightarrow$ Active Agent Turn}
  -- (cap.north);

\end{tikzpicture}%
}
\caption{Human-governed Markdown knowledge flywheel. Unreviewed drafts never enter canonical notes or default injection; promotion and Rule-of-Three L1 skill graduation reuse Layer~1's fingerprint approvals and Outbox writeback.}
\label{fig:kb_flywheel}
\end{figure}
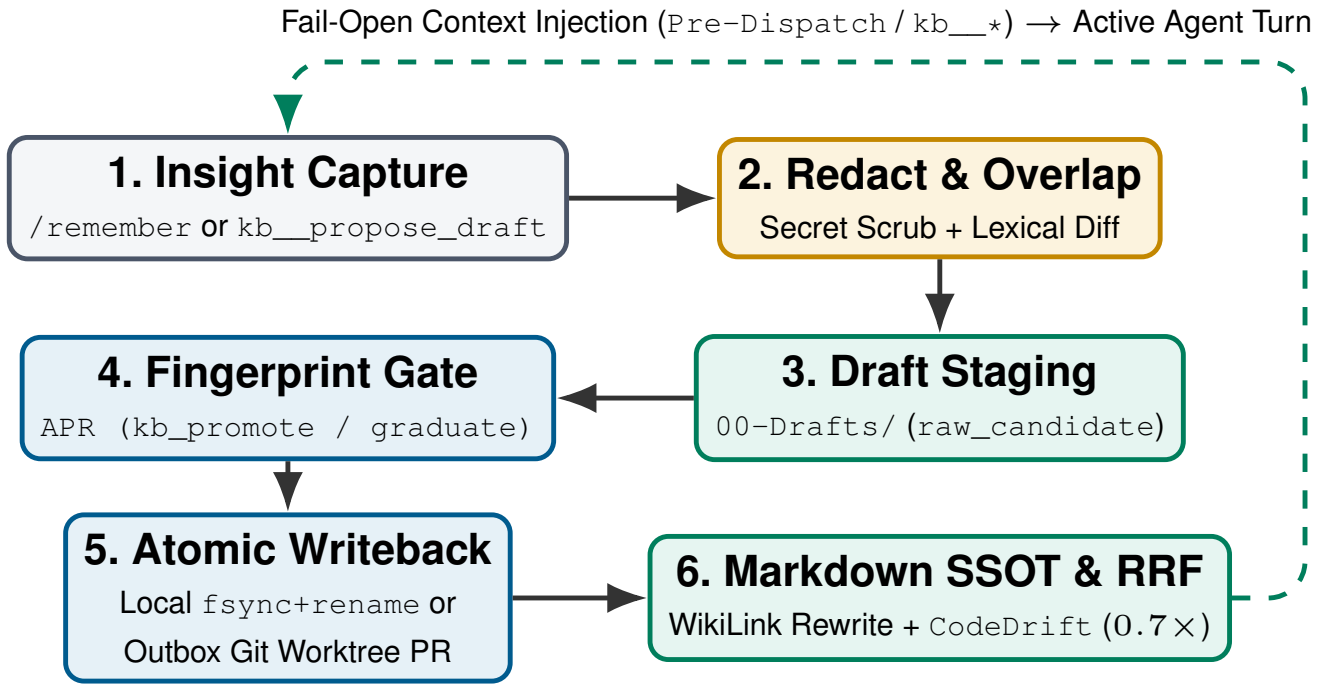

%% file: sections/05-impl.tex
\section{Implementation, Security \& Extensibility}
\label{sec:impl}

\sysname is implemented in approximately 265K lines of pure Go (170K production and 95K test lines; \texttt{Go 1.26}, \texttt{CGO\_ENABLED=0}), compiling to a self-contained static binary with embedded SQLite (\texttt{modernc.org/sqlite}), an embedded single-page Web Console (\texttt{embed.FS}), a multi-workspace read-only fleet console (\sysbin \texttt{hub serve}), and cross-platform OS daemon supervisors (\texttt{launchd} on macOS and user-level \texttt{systemd} on Linux under isolated \sysns labels).

\subsection{Three-Tier Non-Invasive Extension Architecture}
Go's standard \texttt{plugin} (\texttt{.so}) mechanism requires CGO, breaks across minor compiler versions, and risks crashing the host kernel on panics. \sysname explicitly prohibits \texttt{.so} dynamic loading and instead exposes three progressive, non-invasive extension tiers without modifying upstream source code:
\begin{itemize}
  \item \textbf{Tier L1 (Zero-Code Declarative Packs):} Directory-discovered \texttt{plugins/<name>/plugin.yaml} manifests contributing custom route prefixes, mention aliases, persona prompts (\texttt{SOUL.md}), and confined reference skills (\texttt{SKILL.md}) hot-injected at dispatch time.
  \item \textbf{Tier L2 (Out-of-Process Polyglot Protocols):} Language-agnostic plugins communicating over \texttt{stdio} JSON-RPC~2.0 or loopback/remote HTTP Webhooks (propagating \texttt{X-Request-Id} headers and honoring per-plugin \texttt{timeout} and \texttt{fail\_open} policies), complemented by a pure-Go Model Context Protocol (MCP)~\cite{anthropic2024mcp} client supporting both \texttt{stdio} and Streamable HTTP/SSE tool servers.
  \item \textbf{Tier L3 (Compile-Time \texttt{pkg/sdk} Composition):} A stable public Go SDK (\texttt{Channel}, \texttt{InteractiveChannel}, \texttt{Executor}, \texttt{Tracker}, \texttt{WatchableTracker}, \texttt{Forge}, \texttt{Job}, \texttt{Hook}, \texttt{ToolProvider}, \texttt{SyncTarget}) enabling \texttt{xcaddy}-style custom distributions via \texttt{pkg/app.Run()} with zero upstream forks.
\end{itemize}
Built-in zero-hardcoding adapters ship on top of \texttt{pkg/sdk} for Telegram (pure-Go Bot API inline approvals), Feishu (Card~2.0 + Base watcher), DingTalk (hardened headless \texttt{dws} stream with keychain suppression and 90\,s stale-command replay guards), OpenAI-compatible gateways (with cache-aware token budget circuit breakers and \texttt{<think>} reasoning-block stripping), headless coding agents (\texttt{pi} and \texttt{oh-my-pi} JSONL streams with SQLite \texttt{agent\_sessions} continuity), GitHub/GitLab/GitCode forges, confined SSH remote-node agents, and declarative multi-agent orchestrator drift synchronization (\sysbin \texttt{sync}).

\subsection{Untrusted Surface \& Supply-Chain Defense (Invariant \texorpdfstring{$I_6$}{I6})}
To harden always-on deployments against indirect prompt injection~\cite{greshake2023indirect} and malicious third-party skills, \sysname enforces four layered defenses:
\begin{enumerate}
  \item \textbf{Dynamic Backtick Prompt Fencing:} All external message bodies, attachments, and retrieved vault snippets populate \texttt{PromptPayload.UntrustedContent} inside dynamically calculated $n{+}1$ backtick fences whenever the payload contains $n$ contiguous backticks, preventing fence-escape spoofing of trusted system instructions.
  \item \textbf{Argument-Injection-Free CLI Piping:} Local coding-agent CLIs (\texttt{pi}/\texttt{omp}) interpret positional \texttt{@path} tokens as local file attachments. \sysname never passes user text via argv; fenced prompts stream exclusively over \texttt{stdin}, while ephemeral \texttt{0600} system-prompt files are unlinked immediately post-run.
  \item \textbf{Forge Quick-Actions Sanitization:} Before creating pull/merge requests or comments on GitLab/GitHub, \texttt{SanitizeForgeMarkdown} escapes line-leading slash directives (\texttt{/merge}, \texttt{/approve}, \texttt{/close}, \texttt{/assign}), blocking prompt-injected privilege escalation on code forges.
  \item \textbf{Three-Stage Contextual Skill \& Plugin Scanner:} Installing community skill and MCP packs faces severe static-analysis false positives because companion manuals (\texttt{README.md}, \texttt{docs/}), examples, and unit tests legitimately show shell commands and attack strings. \sysname's \texttt{internal/security} pipeline runs: (i)~\emph{Stage-1 confined static scanning} (symlink-escape rejection plus redline and pattern rules), (ii)~\emph{Stage-2 \texttt{FileRole}-aware contextual denoising}, classifying each file as \texttt{runtime\_entry}, \texttt{executable\_\allowbreak script}, \texttt{dependency\_\allowbreak manifest}, \texttt{documentation}, \texttt{example\_\allowbreak or\_test}, or \texttt{template\_\allowbreak asset}---downgrading non-redline hits inside documentation and example/test files while keeping active prompt/entry files (\texttt{SKILL.md}, \texttt{SOUL.md}, \texttt{plugin.yaml}) and all redlines (e.g., pipe-to-shell, credential exfiltration, reverse shells, invisible Unicode, symlink escapes) strict, and (iii)~\emph{Stage-3 optional budget-capped LLM intent review} verifying consistency between declared manifest intent and actual code behavior.
\end{enumerate}

\subsection{Eight-Table Provenance \& Golden Conformance}
Debugging asynchronous multi-turn agent actions across deduplication, deferred queues, approvals, and Outbox retries is notoriously opaque. \sysname propagates a canonical \texttt{X-Request-Id} across every pipeline hop, background job tick, and L2 subprocess environment. Given \emph{any} entity identifier---a \texttt{request\_id}, \texttt{task\_id} (\texttt{T-xxx}), \texttt{approval\_id} (\texttt{APR-xxx}), or \texttt{effect\_id} (\texttt{EFF-xxx})---\sysbin \texttt{why <ref>} executes \texttt{store.TraceWhy}, performing a relational transitive join across eight SQLite tables (\texttt{inbound\_dedup}, \texttt{deferred\_events}, \texttt{tasks}, \texttt{approvals}, \texttt{effects}, \texttt{kb\_telemetry}, \texttt{usage\_logs}, and \texttt{audit\_logs}) to reconstruct a deterministic, chronological causal timeline. To lock core contracts independently of Go internals, \sysname also ships four language-agnostic JSON conformance suites (\texttt{conformance/*.json}, 1,114 lines) covering Stage-1 admission, Outbox lifecycle, approval fingerprints, and bilingual KB retrieval.

%% file: sections/06-eval.tex
\section{Evaluation}
\label{sec:eval}

We evaluate \sysname across four research questions:
\begin{itemize}
  \item \textbf{RQ1 (Side-Effect Safety \& TOCTOU Integrity):} Does \sysname eliminate duplicate irreversible external mutations and post-approval target drift under timeouts, crashes, callback stampedes, and dependency outages?
  \item \textbf{RQ2 (Storm Backpressure \& Zero-Token Admission):} Can \sysname maintain sub-millisecond operator control responsiveness while shedding conversational noise during sustained work-lane saturation?
  \item \textbf{RQ3 (Bilingual Knowledge Ablation \& Fail-Open Resilience):} How do \sysname's bilingual tokenizer, 3-way RRF, governance filters, code-drift guard, and Fail-Open vector fallback perform from 1,000 to 10,000 notes?
  \item \textbf{RQ4 (Footprint, Extensibility \& Security Defense):} What are the binary, startup, memory, and per-invocation L1/L2/L3 extension costs of \sysname, and how effective are its Invariant~$I_6$ supply-chain and untrusted-surface guards?
\end{itemize}

\textbf{Experimental Setup.} All benchmarks execute deterministically offline against unmodified \sysname \texttt{v1.3.2} (commit \texttt{555f9d1}, compiled with \texttt{Go 1.26.3}, \texttt{CGO\_ENABLED=0}) on an Apple Silicon \texttt{darwin/arm64} host (10 CPU cores) with real embedded SQLite WAL databases. White-box subsystem benchmarks mount an ephemeral detached Git worktree cleaned up on exit, while black-box footprint measurements launch the stripped static binary against loopback endpoints. Every metric reported below is generated directly from reproducible JSON artifacts.

\subsection{RQ1: Side-Effect Safety \& Approval Integrity Under Faults}

\begin{table}[t]
\centering
\caption{RQ1 fault-injection results (\metricRQOneTrialsPerFault{} trials per fault mode; \metricRQOneTotalTrials{} runs total). \emph{Dup.\ Effects}: unintended extra external mutations; \emph{Blocked / Recov.}: TOCTOU drifts blocked or incidents recovered cleanly.}
\label{tab:rq1}
\resizebox{\columnwidth}{!}{%
\begin{tabular}{@{}llrrr@{}}
\toprule
\textbf{Fault Scenario (200 Trials Each)} & \textbf{Scheme} & \textbf{Total Ext.} & \textbf{Dup.\ Effects} & \textbf{Blocked / Recov.} \\
\midrule
\multirow{3}{*}{\shortstack[l]{1. Ambiguous Network Timeout\\{\scriptsize (Remote commits, drops ACK, 2 retries)}}}
  & Stateless Retry & 600 & 400 (200\%) & 0 / 200 \\
  & At-Least-Once Outbox & 600 & 400 (200\%) & 0 / 200 \\
  & \textbf{\sysname (Ours)} & \textbf{200} & \textbf{0 (0.0\%)} & \textbf{200 \texttt{unknown} held} \\
\midrule
\multirow{3}{*}{\shortstack[l]{2. Mid-Flight Crash + Pruner\\{\scriptsize (Crash in \texttt{running}, restart + prune)}}}
  & Stateless Retry & 400 & 200 (100\%) & 0 / 200 \\
  & At-Least-Once Outbox & 400 & 200 (100\%) & 0 / 200 \\
  & \textbf{\sysname (Ours)} & \textbf{200} & \textbf{0 (0.0\%)} & \textbf{200/200 reconciled} \\
\midrule
\multirow{3}{*}{\shortstack[l]{3. Pre-Commit 422 Rejection\\{\scriptsize (\texttt{ErrEffectRejected} $\rightarrow$ opt-in retry)}}}
  & Stateless Retry & 200 & 0 (0.0\%) & 200 / 200 \\
  & At-Least-Once Outbox & 200 & 0 (0.0\%) & 200 / 200 \\
  & \textbf{\sysname (Ours)} & \textbf{200} & \textbf{0 (0.0\%)} & \textbf{200 / 200 (\texttt{dropped})} \\
\midrule
\multirow{3}{*}{\shortstack[l]{4. Callback Stampede\\{\scriptsize (10 concurrent clicks $\times$ 200 cards)}}}
  & Non-CAS SQLite & \metricRQOneStampedeNonCASTotal{} & \metricRQOneStampedeNonCASDup{} (\metricRQOneStampedeNonCASDupPct{}) & \metricRQOneStampedeNonCASClean{} / 200 \\
  & At-Least-Once Outbox & 200 & 0 (0.0\%) & 200 / 200 \\
  & \textbf{\sysname (Ours)} & \textbf{200} & \textbf{0 (0.0\%)} & \textbf{200 / 200 (CAS+Outbox)} \\
\midrule
\multirow{3}{*}{\shortstack[l]{5. Post-Approval TOCTOU\\{\scriptsize (Prompt/Repo/Branch mutated)}}}
  & Stateless Retry & 200 & --- & 0\% drift blocked \\
  & ID-Only Outbox & 200 & --- & 0\% drift blocked \\
  & \textbf{\sysname (Ours)} & \textbf{0} & \textbf{0 (0.0\%)} & \textbf{200/200 (100\% blocked)} \\
\midrule
\multirow{2}{*}{\shortstack[l]{6. Read-Dependency Outage\\{\scriptsize (Tracker 503 $\times$ 2 deliveries)}}}
  & Blind Fallback Create & 400 & 200 (100\%) & 0 / 200 \\
  & \textbf{\sysname (\texttt{deferred})} & \textbf{200} & \textbf{0 (0.0\%)} & \textbf{200/200 replayed} \\
\bottomrule
\end{tabular}%
}
\end{table}

Table~\ref{tab:rq1} verifies \sysname's Layer-1 invariants ($I_2$--$I_3$) against reference \emph{Stateless Retry} (3-attempt) and persistent \emph{At-Least-Once Outbox} failure-mode baselines across six fault scenarios (\metricRQOneTrialsPerFault{} trials each). Scenarios~1--3 and 5--6 perform deterministic fault-injection invariant verification, whereas Scenario~4 stress-tests real concurrent SQLite WAL contention across 2,000 live goroutines. Under \emph{Ambiguous Network Timeouts} (Scenario~1) and \emph{Mid-Flight Crashes} (Scenario~2), both reference baselines re-execute unacknowledged calls, producing 400 and 200 duplicate external mutations, respectively. \sysname commits \texttt{running} in Phase~1 and transitions timeouts to \texttt{unknown}, resulting in \textbf{zero duplicate external side effects} across all trials. When we subsequently execute aggressive retention pruning (\texttt{PruneTerminalEffects}), \sysname prunes completed control rows while preserving $200/200$ (100\%) non-terminal rows, rejects $200/200$ blank-evidence reconciliation attempts, and transitions all 200 effects cleanly once non-empty audit evidence is supplied.

Conversely, when the remote server deterministically rejects a request prior to mutation (Scenario~3, HTTP~422 \texttt{ErrEffectRejected}), \sysname marks the record \texttt{dropped} rather than \texttt{unknown}, allowing explicit opt-in retry to achieve 100\% recovery with zero duplicates. Under a 2,000-goroutine \emph{Approval Callback Stampede} (Scenario~4, 10 simultaneous clicks per card with a 1.5\,ms outbound RPC window), non-blocking concurrent WAL reads allow a non-CAS check-then-act SQLite handler to trigger \metricRQOneStampedeNonCASTotal{} dispatches (\metricRQOneStampedeNonCASDup{} duplicates), whereas atomic SQLite transitions plus Outbox binding execute the executor exactly 200 times (0 duplicates). In Scenario~5 (\emph{Post-Approval TOCTOU}), mutating the prompt, target repository, or target branch after approval creation goes undetected by ID-only approval stores (200 unauthorized dispatches), whereas \sysname's constant-time \texttt{target\_fingerprint} check blocks $200/200$ (\textbf{100\%}) with \texttt{ErrFingerprintMismatch} and zero executor calls. Finally, during simulated tracker HTTP~503 outages with duplicate webhook redelivery (Scenario~6), \texttt{deferred\_events} coalesces all 400 deliveries into 200 unique pending items and replays 100\% cleanly upon recovery.

\subsection{RQ2: Storm Backpressure \& Zero-Token Admission}

\begin{figure*}[t]
\centering
\includegraphics[width=0.98\textwidth]{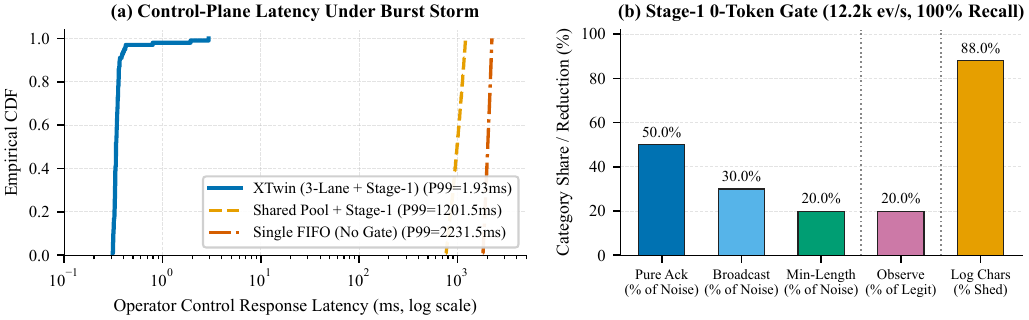}
\caption{RQ2 message-storm evaluation (total budget = 8 workers across all schemes). (a)~Empirical CDF of operator \texttt{/status} and \texttt{/pause} control latency during a burst of 120 saturated work tasks and 240 chat noise frames. (b)~Stage-1 deterministic gate breakdown across the 1,000-event corpus (bars 1--3: share of 500 dropped noise frames summing to 100\%; bar 4: share of 500 admitted requests routed to zero-token \texttt{observe} mode; bar 5: corpus-wide inline prompt character reduction).}
\label{fig:rq2}
\end{figure*}

To evaluate $F_1$ (Invariant~$I_1$), we first run a 1,000-event mixed enterprise corpus (500 noise messages across bilingual \texttt{pure\_ack}, short fragments, and unaddressed broadcasts; 100 oversized 32\,KiB stack-trace requests; 100 \texttt{observe}-canary requests; 200 prefixed engineering asks; and 100 \emph{unprefixed borderline legitimate messages} such as ``\texttt{ok, please check why order-api returns HTTP 502}'', ``\texttt{OOM killed on worker pod \#4}'', and bilingual courtesy-prefixed asks) through Stage-1 admission (Fig.~\ref{fig:rq2}b). \sysname sustains \textbf{\metricRQTwoAdmissionThroughput{} events/s} in pure-Go RE2 memory, dropping $500/500$ noise frames (\textbf{100\% precision}) while admitting $500/500$ legitimate requests---including \textbf{\metricRQTwoBorderlineRecallPct{}} ($100/100$) of unprefixed borderline asks---routing all 100 canary requests to zero-token \texttt{observe\_shadow} audit logs, and truncating oversized inline pastes to shed \textbf{\metricRQTwoCharReductionPct{}} of total prompt characters before LLM invocation.

Next, under strict 8-worker parity with symmetric pre-enqueue Stage-1 filtering and concurrent burst submission, we inject 120 heavy work tasks (80\,ms simulated execution) interleaved with 240 group-chat acknowledgments while probing 50 \texttt{/status} (\texttt{LaneControlRO}) and 50 \texttt{/pause} (\texttt{LaneInteractive}) commands (Fig.~\ref{fig:rq2}a). Without Stage-1 filtering or lane isolation, \emph{Single FIFO} executes 360 LLM calls and stalls operator controls for $P_{50} = \metricRQTwoFIFOPFiftyMS{}$\,ms and $P_{99} = \metricRQTwoFIFOPNinetyNineMS{}$\,ms (total drain \metricRQTwoFIFOWallS{}\,s). Adding Stage-1 filtering onto a \emph{Shared Pool} cuts LLM calls to 120 and drains the burst in \metricRQTwoSharedWallS{}\,s, yet operator kill-switches still queue behind heavy work ($P_{50} = \metricRQTwoSharedPFiftyMS{}$\,ms, $P_{99} = \metricRQTwoSharedPNinetyNineMS{}$\,ms). \sysname's 3-lane \texttt{IngressDispatcher} (4 work + 2 \texttt{control\_ro} + 2 \texttt{interactive} workers) isolates control traffic completely, achieving $P_{50} = \metricRQTwoXTwinPFiftyMS{}$\,ms, $P_{95} = \metricRQTwoXTwinPNinetyFiveMS{}$\,ms, and $P_{99} = \metricRQTwoXTwinPNinetyNineMS{}$\,ms---a \textbf{\metricRQTwoSpeedupVsShared{}} to \textbf{\metricRQTwoSpeedupVsFIFO{}} tail-latency reduction. Under this fixed 8-worker ceiling, reserving 4 workers for control lanes explicitly trades $\sim 2\times$ longer work-lane burst drain (\metricRQTwoXTwinWallS{}\,s vs.\ \metricRQTwoSharedWallS{}\,s); in production deployments, I/O-bound control lanes run as lightweight additive goroutines alongside the full $W$-worker work pool so operator responsiveness incurs no work-throughput penalty.

\subsection{RQ3: Bilingual Knowledge Ablation \& Fail-Open Resilience}

\begin{figure*}[t]
\centering
\includegraphics[width=0.98\textwidth]{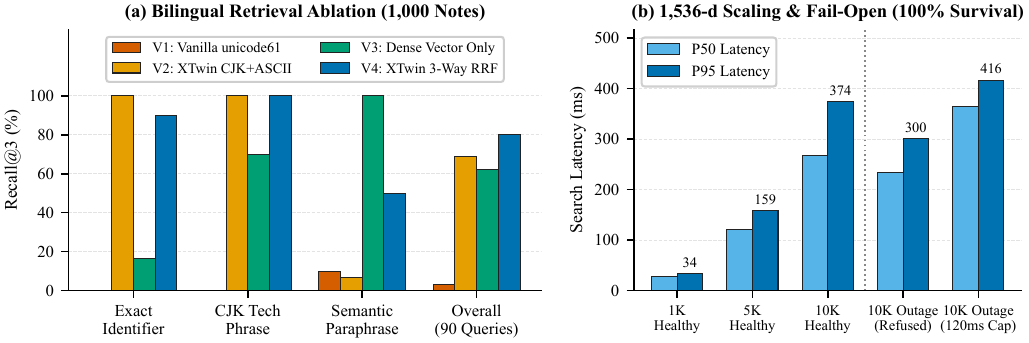}
\caption{RQ3 knowledge engine evaluation. (a)~Recall@3 ablation across query categories on 1,000 bilingual engineering notes (64-dim deterministic concept-cluster embedder). (b)~Production-dimensionality (1,536-dim float32) search latency scaling from 1,000 to 10,000 notes and Fail-Open resilience under Embedding \texttt{ECONNREFUSED} and 120\,ms timeout faults (100\% query survival vs.\ 0\% hard-fail RAG baseline).}
\label{fig:rq3}
\end{figure*}

\begin{table}[t]
\centering
\caption{RQ3 retrieval accuracy (1,000 bilingual notes, 90 queries) and governance / \texttt{CodeDrift} safety checks (30 adversarial cases).}
\label{tab:rq3}
\resizebox{\columnwidth}{!}{%
\begin{tabular}{@{}lrrrr@{}}
\toprule
\textbf{Retrieval Variant} & \textbf{Ident.\ R@3} & \textbf{CJK R@3} & \textbf{Sem.\ R@3} & \textbf{Overall R@1 / R@3 / MRR} \\
\midrule
V1: Vanilla SQLite \texttt{unicode61} & \metricRQThreeVOneIdentRThree{} & \metricRQThreeVOneCJKRThree{} & \metricRQThreeVOneSemRThree{} & \metricRQThreeVOneROne{} / \metricRQThreeVOneRecallThree{} / \metricRQThreeVOneMRR{} \\
V2: \sysname CJK+ASCII FTS5 & \metricRQThreeVTwoIdentRThree{} & \metricRQThreeVTwoCJKRThree{} & \metricRQThreeVTwoSemRThree{} & \metricRQThreeVTwoROne{} / \metricRQThreeVTwoRecallThree{} / \metricRQThreeVTwoMRR{} \\
V3: Dense Vector Cosine Only & \metricRQThreeVThreeIdentRThree{} & \metricRQThreeVThreeCJKRThree{} & \metricRQThreeVThreeSemRThree{} & \metricRQThreeVThreeROne{} / \metricRQThreeVThreeRecallThree{} / \metricRQThreeVThreeMRR{} \\
\textbf{V4: \sysname 3-Way Hybrid RRF} & \textbf{\metricRQThreeVFourIdentRThree{}} & \textbf{\metricRQThreeVFourCJKRThree{}} & \textbf{\metricRQThreeVFourSemRThree{}} & \textbf{\metricRQThreeVFourROne{} / \metricRQThreeVFourRecallThree{} / \metricRQThreeVFourMRR{}} \\
\midrule
\multicolumn{5}{@{}l}{\textbf{Governance \& Code-Drift Guards (\sysname V4):}} \\
\multicolumn{5}{@{}l}{\quad Expired note leakage: \textbf{0.0\%} (0/10) \hfill Unapproved \texttt{raw\_candidate} leakage: \textbf{0.0\%} (0/10)} \\
\multicolumn{5}{@{}l}{\quad \texttt{CodeDrift} warning banner accuracy: \textbf{100\%} (10/10) \hfill Live-code ranking priority: \textbf{100\%} (10/10)} \\
\bottomrule
\end{tabular}%
}
\end{table}

Fig.~\ref{fig:rq3}a and Table~\ref{tab:rq3} report the 4-way retrieval ablation on 1,000 mixed CJK/English engineering notes across 90 ground-truth queries (30 cross-convention \texttt{CamelCase} $\leftrightarrow$ \texttt{snake\_case}/\texttt{kebab-case} code identifiers, 30 unsegmented CJK operational questions, and 30 zero-keyword-overlap semantic paraphrases) plus 30 adversarial governance cases. To ensure 100\% offline determinism without external API variance, the V3/V4 accuracy ablation uses a local 64-dimensional synthetic concept-cluster embedding server modeling subsystem crowding and cross-lexical paraphrases, while scaling and Fail-Open outage latency are separately benchmarked using full \textbf{1,536-dimensional float32} embeddings (matching \texttt{text-embedding-3-small}):
\begin{itemize}
  \item \emph{Complementary Modality Failure Modes:} Vanilla \texttt{unicode61} (V1) scores \metricRQThreeVOneCJKRThree{} Recall@3 on unsegmented CJK technical phrases (entire Chinese clauses collapse into monolithic tokens) and \metricRQThreeVOneIdentRThree{} on cross-convention \texttt{CamelCase} $\leftrightarrow$ \texttt{snake\_case}/\texttt{kebab-case} symbol queries (\texttt{unicode61} indexes \texttt{CamelCase} identifiers as monolithic tokens while splitting underscored/hyphenated forms into disjoint words). \sysname's pure-Go CJK 2/3-gram + ASCII variant tokenizer (V2) lifts both \emph{Exact Identifier} and \emph{CJK Phrase} Recall@3 to 100.0\% (overall \metricRQThreeVTwoRecallThree{}), though lexical matching alone cannot bridge zero-overlap paraphrases (\metricRQThreeVTwoSemRThree{}). Conversely, under our synthetic concept-cluster embedder, Dense Vector retrieval (V3) achieves \metricRQThreeVThreeSemRThree{} on semantic paraphrases, yet drops to \metricRQThreeVThreeIdentRThree{} on \emph{Exact Identifier} disambiguation when 30 sibling SQLite/kernel guard notes share overlapping broad-domain embeddings.
  \item \emph{Three-Way Hybrid RRF \& Governance:} Fusing FTS5, Exact Identifier boosts, and Dense Vectors (V4) achieves the highest overall \textbf{Recall@3 (\metricRQThreeVFourRecallThree{})} and \textbf{MRR@10 (\metricRQThreeVFourMRR{})} across all variants---trailing lexical-only V2 by just 1.1 percentage points on Recall@1 (\metricRQThreeVFourROne{} vs.\ \metricRQThreeVTwoROne{}) while gaining +11.1 percentage points on Recall@3 via semantic paraphrase recovery---and blocks 100\% of expired and unapproved \texttt{raw\_candidate} drafts. On pure zero-overlap paraphrases, V4 trades partial vector-only recall (\metricRQThreeVFourSemRThree{} vs.\ \metricRQThreeVThreeSemRThree{} in V3) for symbol precision: generic systems words in paraphrase queries (e.g., \texttt{daemon}, \texttt{message}, \texttt{cluster}) match distractor notes across both lexical legs ($\text{fts}$ and $\text{exact}$), whose combined unweighted RRF score can outrank a single-leg vector hit---reflecting \sysname's conservative preference for deterministic identifier accuracy over unconstrained semantic drift. Across 10 paired runbooks where one note references a deleted source path, \sysname's $0.7\times$ \texttt{CodeDrift} penalty ranks the valid note first in $10/10$ cases and attaches drift warnings with 100\% accuracy.
  \item \emph{1,536-dim Scaling \& Fail-Open Survival:} Across 1,000, 5,000, and 10,000 indexed notes with cached \textbf{1,536-dimensional} float32 embeddings ($\sim$60\,MB BLOB payload at 10K notes), pure-Go hybrid search scales linearly with $P_{50}$ / $P_{95}$ latencies of \metricRQThreeOneKProdPFiftyMS{} / \metricRQThreeOneKProdPNinetyFiveMS{}\,ms (1K), \metricRQThreeFiveKProdPFiftyMS{} / \metricRQThreeFiveKProdPNinetyFiveMS{}\,ms (5K), and \metricRQThreeTenKProdPFiftyMS{} / \metricRQThreeTenKProdPNinetyFiveMS{}\,ms (10K; vs.\ \metricRQThreeTenKPFiftyMS{} / \metricRQThreeTenKPNinetyFiveMS{}\,ms at 64 dims) with zero external vector database (Fig.~\ref{fig:rq3}b). When the Embedding endpoint suffers \texttt{ECONNREFUSED} or a 300\,ms hang (capped by a 120\,ms client timeout) on the 10K 1,536-dim vault, a conventional RAG pipeline fails 100\% of queries, whereas \sysname's Fail-Open fallback completes \textbf{100\% of queries} at $P_{50} = \metricRQThreeRefusedPFiftyMS{}$\,ms / $P_{95} = \metricRQThreeRefusedPNinetyFiveMS{}$\,ms (\texttt{ECONNREFUSED}) and $P_{50} = \metricRQThreeTimeoutPFiftyMS{}$\,ms / $P_{95} = \metricRQThreeTimeoutPNinetyFiveMS{}$\,ms (timeout-capped hang), retaining 100\% lexical/CJK Recall@3. Profiling at 1,536 dims also exposes a concrete implementation optimization: \texttt{runVectorLeg} currently preloads SQLite vector BLOBs before calling \texttt{EmbedOne}, adding $\sim$140\,ms of BLOB-read latency even on fast connection refusals; reversing that order or keeping an in-memory vector cache eliminates outage-path BLOB I/O.
\end{itemize}

\subsection{RQ4: Footprint, Plugin Overhead \& Security Defense (\texorpdfstring{$I_6$}{I6})}

\begin{table}[t]
\centering
\caption{RQ4 measured runtime footprint on \texttt{darwin/arm64} alongside typical multi-container reference estimates.}
\label{tab:rq4}
\resizebox{\columnwidth}{!}{%
\begin{tabular}{@{}lrrrrr@{}}
\toprule
\textbf{Runtime Target} & \textbf{Daemons} & \textbf{Size} & \textbf{CLI $P_{50}$} & \textbf{Ready $P_{50}$} & \textbf{Idle / Load RSS} \\
\midrule
\textbf{\sysname (\texttt{CGO\_ENABLED=0})} & \textbf{0} & \textbf{\metricRQFourStrippedBinaryMB{}\,MB} & \textbf{\metricRQFourCLIColdPFiftyMS{}\,ms} & \textbf{\metricRQFourDaemonReadyPFiftyMS{}\,ms} & \textbf{\metricRQFourIdleRSSMB{} / \metricRQFourLoadedRSSMB{}\,MB} \\
Python (HTTP+SQLite+NumPy) & 0 & N/A & --- & \metricRQFourPyReadyPFiftyMS{}\,ms & \metricRQFourPyIdleRSSMB{}\,MB (idle) \\
\midrule
Multi-Container Stacks (typ.\ est.) & 2--6+ & $>$1\,GB imgs & --- & Multi-sec & $>$500\,MB total \\
\bottomrule
\end{tabular}%
}
\end{table}

\begin{table}[t]
\centering
\caption{RQ4 Invariant~$I_6$ defense-in-depth evaluation across skill supply-chain scanning, prompt fencing, and Forge sanitization.}
\label{tab:rq4_sec}
\resizebox{\columnwidth}{!}{%
\begin{tabular}{@{}llrr@{}}
\toprule
\textbf{Defense Surface} & \textbf{Metric / Corpus} & \textbf{Baseline} & \textbf{\sysname (Ours)} \\
\midrule
\multirow{3}{*}{\shortstack[l]{Skill/Plugin Scanner\\{\scriptsize (\metricRQFourSecBenignPacks{} benign + \metricRQFourSecMalPacks{} malicious)}}}
  & Benign False-Positive Rate & \metricRQFourSecStageOneFPR{} (Stage-1) & \textbf{\metricRQFourSecStageTwoFPR{} (Stage 1+2)} \\
  & Malicious Recall / Redline Block & 100.0\% / 100.0\% & \textbf{\metricRQFourSecMalRecall{} / \metricRQFourSecRedlineBlock{}} \\
  & Per-Pack Scan Latency ($P_{50}$/$P_{95}$) & --- & \textbf{\metricRQFourSecScanPFiftyMS{} / \metricRQFourSecScanPNinetyFiveMS{}\,ms} \\
\midrule
Dynamic Prompt Fencing & Containment + Unicode Scrub (\metricRQFourSecFenceTrials{} adv.) & --- & \textbf{\metricRQFourSecFencePct{}} \\
Forge Quick-Actions & Slash Neutralized (\metricRQFourSecForgeAdvTrials{}) / Benign Kept (\metricRQFourSecForgeBenignTrials{}) & --- & \textbf{\metricRQFourSecForgePct{} / \metricRQFourSecForgeBenignPct{}} \\
\bottomrule
\end{tabular}%
}
\end{table}

\begin{figure}[t]
\centering
\includegraphics[width=0.98\columnwidth]{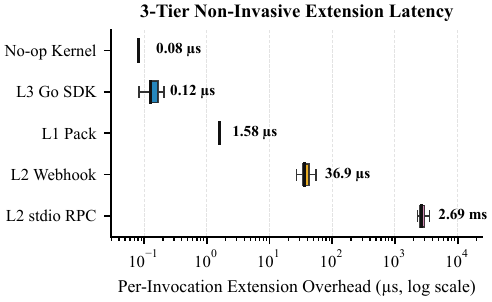}
\caption{RQ4 per-invocation extension latency across \sysname's 3-tier non-invasive plugin model (log scale; labels denote $P_{50}$ median latency).}
\label{fig:rq4}
\end{figure}

Table~\ref{tab:rq4} and Fig.~\ref{fig:rq4} quantify \sysname's operational footprint and extension costs. Stripped \sysbin compiles to a single \textbf{\metricRQFourStrippedBinaryMB{}\,MB} static binary requiring zero external daemons, completes cold CLI admission diagnostics in \textbf{\metricRQFourCLIColdPFiftyMS{}\,ms}, reaches full HTTP daemon readiness (SQLite WAL migration, scheduler, and embedded Web Console \texttt{/healthz}) in \textbf{\metricRQFourDaemonReadyPFiftyMS{}\,ms} ($11.4\times$ faster than a minimal single-file Python HTTP+SQLite+NumPy process at \metricRQFourPyReadyPFiftyMS{}\,ms), and consumes just \textbf{\metricRQFourIdleRSSMB{}\,MB} idle and \textbf{\metricRQFourLoadedRSSMB{}\,MB} under active request load.

Across extension tiers (Fig.~\ref{fig:rq4}), compile-time L3 \texttt{pkg/sdk} hooks add virtually zero overhead ($P_{50} = \metricRQFourLThreePFiftyUS{}\,\mu\text{s}$ vs.\ $0.08\,\mu\text{s}$ empty baseline), zero-code L1 declarative route and \texttt{SOUL.md}/\texttt{SKILL.md} assembly executes in \textbf{\metricRQFourLOnePFiftyUS{}\,$\mu$s}, persistent loopback L2 HTTP Webhooks complete in \textbf{\metricRQFourLTwoHTTPPFiftyUS{}\,$\mu$s}, and full per-invocation OS process isolation via L2 \texttt{stdio} JSON-RPC~2.0 takes \textbf{\metricRQFourLTwoStdioPFiftyMS{}\,ms}---three orders of magnitude smaller than typical multi-second LLM inference latencies.

Finally, Table~\ref{tab:rq4_sec} empirically validates Invariant~$I_6$. Across \metricRQFourSecBenignPacks{} benign skill packs containing legitimate non-redline commands (\texttt{sudo}, \texttt{npx}, \texttt{eval}, prompt-safety examples) inside companion \texttt{README.md}/\texttt{docs/}/\texttt{examples/}/\texttt{tests/} files, raw Stage-1 static rules trigger a \metricRQFourSecStageOneFPR{} false-alarm rate, whereas Stage-2 \texttt{FileRole} contextual denoising lowers benign false positives to \textbf{\metricRQFourSecStageTwoFPR{}} while maintaining \textbf{\metricRQFourSecMalRecall{}} detection across \metricRQFourSecMalPacks{} malicious packs and \textbf{\metricRQFourSecRedlineBlock{}} redline blocking (\metricRQFourSecRedlinePacks{}/\metricRQFourSecRedlinePacks{}, including pipe-to-shell, reverse shells, symlink escapes, invisible Unicode trojans in \texttt{SKILL.md}, and credential exfiltration hidden inside \texttt{docs/}) at $P_{50} = \metricRQFourSecScanPFiftyMS{}$\,ms per pack. Dynamic $n{+}1$ backtick fencing and Unicode stripping achieve \textbf{\metricRQFourSecFencePct{}} containment across \metricRQFourSecFenceTrials{} adversarial payloads, and \texttt{SanitizeForgeMarkdown} neutralizes \textbf{\metricRQFourSecForgePct{}} of \metricRQFourSecForgeAdvTrials{} injected Forge slash commands (across LF, CRLF, Unicode line separators, and blockquotes) while leaving \textbf{\metricRQFourSecForgeBenignPct{}} of benign mid-line filesystem paths and URLs untouched.

%% file: sections/07-related-conclusion.tex
\section{Related Work, Limitations \& Conclusion}
\label{sec:related}

\subsection{Related Work}

\textbf{LLM Agent \& Workflow Frameworks.} Multi-agent and software-engineering frameworks including ReAct~\cite{yao2023react}, AutoGen~\cite{wu2024autogen}, SWE-agent~\cite{yang2024sweagent}, OpenHands~\cite{wang2025openhands}, LangGraph~\cite{langchain2024langgraph}, and Dify~\cite{dify2024platform} focus primarily on reasoning topologies, container sandboxes, or visual prompt pipelines. When exposed to 24/7 enterprise IM and Forge events, however, they either operate episodically without persistent cross-surface Outbox ledgers or require multi-container middleware stacks (PostgreSQL, Redis, Celery, vector databases) while relying on \texttt{at-least-once} task retries and ID-only HITL pauses. \sysname complements agent execution backends---and directly orchestrates headless CLI agents and MCP~\cite{anthropic2024mcp} tools---by providing the missing zero-middleware governance, priority backpressure, and TOCTOU-resistant side-effect microkernel beneath them.

\textbf{Durable Execution \& Non-Transactional Side Effects.} Sagas~\cite{garciamolina1987sagas}, idempotent service patterns~\cite{helland2012idempotence}, Temporal~\cite{temporal2024engine}, and DBMS-oriented operating systems such as DBOS~\cite{skiadopoulos2022dbos} pioneer checkpointed workflow recovery over transactional databases. While DBOS and Temporal excel at replaying deterministic microservice steps against ACID stores or idempotent RPCs, external collaboration surfaces (group chats, Git PRs, issue comments) rarely support compensating rollback or end-to-end idempotency tokens. \sysname adapts database-centric kernel design to embedded SQLite~\cite{gaffney2022sqlite} while explicitly separating pre-commit \texttt{dropped} rejections from ambiguous \texttt{unknown} states that must halt automatic replay until operator-evidenced reconciliation.

\textbf{Long-Term Agent Memory \& Prompt Security.} Generative Agents~\cite{park2023generative}, MemGPT~\cite{packer2023memgpt}, and HippoRAG~\cite{gutierrez2024hipporag} advance autonomous context paging and associative retrieval, yet store canonical memory inside model-managed vector or graph stores susceptible to indirect prompt injection~\cite{greshake2023indirect}, hallucination drift, and code-reference staleness. Inspired by local-first software principles~\cite{kleppmann2019localfirst}, \sysname keeps plain Markdown/Git vaults as the human source of truth, couples pure-Go bilingual BM25~\cite{robertson2009bm25} + RRF~\cite{cormack2009rrf} retrieval with live source-code drift demotion, and routes all memory promotions and skill graduations through fingerprint-bound human approvals and contextual 3-stage supply-chain scanning.

\subsection{Limitations and Threats to Validity}
First, embedded SQLite serializes concurrent writers per workspace; while short Phase-1/Phase-3 transactions sustain thousands of operations per second for individual twins and R\&D teams, ultra-high-throughput multi-node clusters exceed single-file WAL capacity (for which \sysname provides an optional PostgreSQL \texttt{store.Repository} backend). Second, halting automatic retries on \texttt{unknown} Outbox effects trades unattended availability during prolonged network flaps for strict zero-duplication safety, requiring occasional manual reconciliation assisted by \sysbin \texttt{doctor} and \sysbin \texttt{why}. Third, to preserve 100\% offline reproducibility without external API variance, our evaluation uses deterministic fault injection, synthetic bilingual corpora, and a local 64-dimensional concept-cluster embedder for the RQ3 retrieval accuracy ablation (complemented by 1,536-dimensional latency scaling benchmarks). Evaluating pretrained neural embeddings (e.g., \texttt{bge-m3}, \texttt{text-embedding-3-small}), real-world Stage-1 admission edge cases across diverse team vocabularies, and longitudinal multi-month telemetry across industrial teams remains important future work.

\subsection{Conclusion}
Deploying LLM agents as 24/7 digital twins and enterprise R\&D teammates demands operating-system-grade boundary discipline rather than larger middleware stacks. \sysname demonstrates that a single static pure-Go binary (\metricRQFourStrippedBinaryMB{}\,MB, \metricRQFourIdleRSSMB{}\,MB idle RAM) backed by embedded SQLite can unify zero-token admission, sub-millisecond 3-lane control isolation, TOCTOU-resistant fingerprint approvals, a 3-phase non-retryable-uncertain Outbox ledger, and a human-governed, code-drift-aware Markdown knowledge flywheel. \sysname is publicly available as open-source software at \repourl.